\documentclass[aps,pra,preprint,nofootinbib,superscriptaddress]{revtex4-2}

\usepackage{amsmath,amssymb,amsthm,bm}
\usepackage{graphicx}

\graphicspath{{./}{figures/}}
\usepackage[colorlinks=true,linkcolor=blue,citecolor=blue,urlcolor=blue]{hyperref}

\newcommand{\I}{\mathbb{1}}
\newcommand{\ket}[1]{\left|#1\right\rangle}
\newcommand{\bra}[1]{\left\langle#1\right|}
\newcommand{\proj}[1]{\ket{#1}\!\bra{#1}}
\newcommand{\Tr}{\operatorname{Tr}}
\newcommand{\rank}{\operatorname{rank}}
\newcommand{\Var}{\operatorname{Var}}
\newcommand{\arxiv}[1]{\href{https://arxiv.org/abs/#1}{arXiv:#1}}
\newcommand{\doilink}[2]{\href{https://doi.org/#1}{#2}}
\newcommand{\bth}{\bm\theta}

\newtheorem{theorem}{Theorem}
\newtheorem{lemma}{Lemma}
\newtheorem{proposition}{Proposition}
\newtheorem{corollary}{Corollary}

\theoremstyle{definition}
\newtheorem{definition}{Definition}
\theoremstyle{remark}

\begin{document}

\newlength{\figw}\setlength{\figw}{\columnwidth}
\ifdim\figw>10cm\setlength{\figw}{8.5cm}\fi

\title{Key-rank bounds and precision trade-offs for post-exposure selection in private distributed quantum sensing}

\author{Nalan Kand\i rmaz}
\affiliation{Department of Physics, Mersin University, Mersin, T\"urkiye}

\date{\today}

\begin{abstract}
In existing protocols for private distributed sensing, the function of the
local parameters that may be estimated is fixed by the probe \emph{before} the
parameters act. We ask what it costs to defer that choice: a key holder selects,
after exposure, which of several parameter combinations becomes accessible,
while sensors and eavesdroppers without the key learn nothing. Our main results
are lower bounds on the key. Under strong keyless privacy, making $m$
orthogonal directions selectable requires a key-holder state of rank at least
$m+1$; and when only the selected block is released, attaining the full
directional precision of $N$ sensor qubits held in $n$ blocks requires rank at
least $2^n$, that is, $n$ qubits of stored key. These are metrological analogues of the one-time-pad key bound, but the
protected object is Fisher information about a parameter generated after
distribution. Both bounds are tight. The full-precision bound is met by GHZ
blocks that each share one key qubit. For single-qubit blocks the whole trade-off is
controlled by the key entropy: the total selectable precision never exceeds the key entropy,
$S(\rho_{\rm key})\le\log_2r$ for a key of rank $r$, and explicit constructions approach the bound along a family of key ranks. At the
minimum rank $n+1$ the optimum is exactly $4n/(1+\sqrt n)^2<4$, attained only by
an optimally weighted star-supported sensor--key state. Encrypted quantum cloning of logical GHZ qubits also attains
the full-precision bound, without improving on keyed GHZ blocks, and its probe
register must itself be counted as key: if it is discarded and
may be intercepted, keyless privacy and nonzero precision exclude each other
for every decoder acting on the selected block and the remaining key. Under local dephasing the largest selectable precision of a block is $g_b\eta^{2g_b}$, which fixes an optimal block size.
\end{abstract}

\maketitle

\section{Introduction}

Distributed quantum sensing estimates parameters imprinted at separated
locations~\cite{Degen2017,GLM2011,Proctor2018,Ge2018,Eldredge2018}, and as
sensor networks grow, the question of \emph{who} may learn \emph{which}
parameter has become as important as the attainable precision. In private
parameter estimation a shared entangled probe is engineered so that only a
prescribed function of the local parameters can be estimated, privacy being
expressed as a rank-one quantum Fisher information (QFI) matrix along the
permitted direction~\cite{Shettell2022,Hassani2025PRL,Bugalho2025}. The network form of
the task was introduced in Ref.~\cite{Shettell2022b}, which secures the
evaluation of a linear function $\sum_ik_i\theta_i$ of the local parameters so
that the participants learn the function value and nothing about the individual
parameters, with the estimation certified by a verification protocol against
dishonest nodes; the companion question of delegating the measurement itself to
an untrusted party is treated in Ref.~\cite{ShettellMarkham2022}. GHZ probes
realize this optimally for a fixed linear function~\cite{Bugalho2025}, the
protocol has been demonstrated with verified three-photon GHZ
states~\cite{Ho2024} and with a noise-robust GHZ source~\cite{LaurentPuig2026}, its
composable security has been established~\cite{SolomonsMarkham2025}, privacy and
integrity of remote estimation have been certified~\cite{Rosati2026}, its entanglement-distribution cost over lossy channels has
been analyzed~\cite{Ueda2026}, privacy criteria have been extended beyond
rank-one structures~\cite{Namkung2026} and to anonymous
settings~\cite{APPE2025}, and a QFI duality shows that saturating the target
direction leaves no information in orthogonal directions, together with the
states that saturate it~\cite{Farokhi2026}. In the converse direction, private
correlations have been shown to certify a sensing capability, so that privacy
resources and metrological resources are related in both
senses~\cite{Wang2026}. Privacy itself has been quantified in several further
ways: information-geometrically, up to a finite accuracy in state
discrimination~\cite{Bianchi2026}; through the correlation geometry that governs
local--global information flow~\cite{GongChuLi2026}; and in the
differential-privacy sense, where the mechanism that hides the local data is
itself the resource~\cite{Spencer2026}. The network architecture can also be
used to enhance it, as in causal-order switching combined with probe
squeezing~\cite{Cui2026}. For continuous-variable networks,
complete privacy with finite-energy Gaussian probes is possible only for two
parties, and optimal Gaussian private networks have been
characterized~\cite{deOliveira2026,Alushi2026,Yoo2026}; in the single-user
remote setting, private phase estimation over a lossy channel has been analyzed
with continuous-variable states~\cite{Kianvash2026}. In all of this work the
permitted function is chosen when the probe is prepared, before the parameters
act.

This ordering restricts the accessible directions, and the duality above says
how severely. Committing the probe to one direction does not merely favour that direction:
at Heisenberg precision it leaves \emph{exactly} zero Fisher information in
every other direction~\cite{Farokhi2026}. The choice of function is therefore
irreversible, and it has to be made before the parameters act.

A network monitoring for a localized transient needs the opposite order. Sensor arrays
operated by mutually distrustful parties -- the setting in which private
estimation is posed, and for which secure networks of clocks are the
application named in Ref.~\cite{Shettell2022b} -- run continuously, and which
sub-region of such an array carries a signal is settled by where the event
falls, not by the experimenter beforehand. The probe must be distributed and
the local phases imprinted while that is still unknown. A probe committed in
advance to the sum over the whole array is committed to a direction in which
the signal of one region sits among parameters that carry nothing, and by the
duality no other combination survives to be read instead. This motivates a menu
of selectable directions: each candidate region selectable at the precision its own sensors
can support, the choice settled after exposure, and the phases of the regions
not selected still private from the sensors that hold them. A related motivation appears in the encrypted-cloning
literature, where the canonical protocol has been enlarged to secret-sharing
access structures offering alternative, delayed redemption
paths~\cite{Gianini2026c}, equipped with relational diagnosis to guide the
choice among them~\cite{Gianini2026d}, and related to quantum secret
sharing~\cite{Hillery1999,Cleve1999,LimLo2026}, where the achievable access
structures have themselves been mapped out~\cite{Khanian2026}. What that line of
work has done
for the recovery of a \emph{state}, we do here for the accessibility of
\emph{Fisher information}. We call the resulting requirement post-exposure
selection: several parameter combinations are selectable, a key holder decides
after all local exposures which one becomes accessible, sensors and
eavesdroppers without the key learn nothing, and the selected readout reveals
nothing about the combinations that were not selected. The scope of the last
condition should be stated at once. It refers to the standard release model, in
which the sensors deliver only the selected block; a key holder who collects
every block together with the key can in principle access every block
parameter; obliviousness against the key holder is not required in the present
access model~\cite{Lo1997}. The primitive is therefore defined against sensors and
eavesdroppers, and the key holder is trusted, as in any key-based
construction.

\paragraph*{Contributions.}
Our results concern the key resources this functionality requires. All of them
hold within the access model of Sec.~\ref{sec:model} and the strong privacy
condition (P2$'$) defined there.
\begin{itemize}
\item \emph{Key cost of selectability.} Selecting among $m$ directions requires
a key of rank at least $m+1$ (Theorem~\ref{thm:keym}). The proof rests on a
mirror lemma that transfers each sensor generator to a commuting Hermitian
operator on the key-holder's register, whereupon the global QFI matrix becomes a
classical covariance over the key's support and its rank is bounded by the key
rank.
\item \emph{Key cost of full precision.} Attaining the full precision $N$ with
$n$ blocks requires rank at least $2^n$ (Theorem~\ref{thm:key2n}), the
metrological counterpart of the one-time-pad key bound~\cite{AMTW2000}. The
bound is met by the simplest keyed construction, GHZ blocks that each share one
key qubit (Proposition~\ref{prop:keyedghz}), which saturates the elementary
ceiling $\sum_sF_s\le N$ (Lemma~\ref{lem:bound}).
\item \emph{Entropy bound at every rank.} For single-qubit blocks the total
selectable precision never exceeds the key entropy,
$\sum_kF_k\le S(\rho_{K'})\le\log_2r$, a bound approached along the ranks $r=2^d+n-d$ up to corrections of order $n/r$ (Theorem~\ref{thm:entropy}); the whole trade-off reduces to a
weighted problem on the hypercube (Proposition~\ref{prop:everyrank}). Near-full
precision therefore also needs an exponentially large key rank.
\item \emph{Exact trade-off at minimum rank.} For single-qubit blocks at key
rank $n+1$ the largest total precision is $4n/(1+\sqrt n)^2<4$, attained only by
an optimally weighted star-supported state (Theorem~\ref{thm:star}); for two
blocks we resolve the whole curve (Theorem~\ref{thm:n2}). The two ends of the
trade-off therefore scale differently: bounded at rank $n+1$, linear in $n$ at
rank $2^n$.
\item \emph{Encrypted cloning as a realization.} Encrypted quantum
cloning~\cite{YamaguchiKempf2026} of logical qubits stored in GHZ blocks also
meets the full-precision bound, with perfect keyless privacy for probes with
vanishing $\sigma_y$ component (Theorems~\ref{thm:local}--\ref{thm:privacy}).
It does not improve on keyed GHZ blocks in these figures of merit, and its probe
register must be counted as key: if it is discarded and may be intercepted, then
keyless privacy and nonzero precision exclude each other for every decoder acting
on the selected block and the remaining key, and not merely for the standard one
(Proposition~\ref{prop:A}).
\item \emph{Scope and noise.} A key holder who receives every block, rather
than the selected one alone, obtains the full rank-$n$ Fisher-information
matrix, so selective privacy is a property of the release model and no
obliviousness against the key holder is claimed
(Proposition~\ref{prop:oblivious}). Under local dephasing the largest selectable precision of a block is $g_b\eta^{2g_b}$, which fixes an optimal block size
(Proposition~\ref{prop:noise}).
\end{itemize}
Shared keys have been used in metrology before, to hide a fixed parameter from
an eavesdropper in transit~\cite{Huang2019}, but not to defer the choice of the
estimated function. Neither bound follows from the known key-size bounds for
private quantum channels~\cite{AMTW2000,NayakSen2006} or from share-size bounds
in quantum secret sharing~\cite{Gottesman2000,Imai2005}, because the protected
object is generated after distribution. The resource bounds of Sec.~\ref{sec:keycost} do not depend on the encrypted-cloning realization of Sec.~\ref{sec:ghz}.

The construction that motivated this work is recent. Encrypted quantum
cloning~\cite{YamaguchiKempf2026} distributes an unknown qubit into several
individually inaccessible signals, any one and only one of which can be
recovered with a shared key; it has been demonstrated
experimentally~\cite{YamaguchiExp2026}, generalized to
qudits~\cite{Ceara2026}, analyzed as a confidentiality primitive with
parity-dependent leakage of unauthorized
subsets~\cite{Gianini2026a,Gianini2026b,Bai2026}, classified according to the
multipartite entanglement resources beyond maximal entanglement that it
requires~\cite{RoyGupta2026}, and its noise-induced
effective channels have been characterized~\cite{Li2026}, including the
parity-dependent Pauli permutation that noise on the selected signal induces on
the recovered qubit and the invisibility of noise on the other signals. In a companion
work~\cite{Companion} we showed that a local rotation on one encrypted signal
becomes, after decryption, a Pauli dephasing channel with a clone-parity
dependent Fisher-information switch. That work treats a single sensing
parameter on single-qubit clones. It contains no key-cost bound, no
decoder-independent privacy statement, no GHZ-block construction and no
selectability ceiling; the resource bounds above were not considered there.
The single-arm channel enters here only as the $g_b=1$ case of
Lemma~\ref{lem:pull}, an exact pull-through identity proved for every $n$ and
arbitrary local unitaries.

\section{Setting, figures of merit and threat model}
\label{sec:model}

\paragraph{Sensors and protocols.}
$N$ sensors each hold one qubit and imprint an unknown phase once,
$U_j(\theta_j)=e^{-i\theta_jZ_j/2}$. A protocol consists of (i) an initial state
on the sensor qubits and auxiliary registers, prepared and distributed before
exposure, among which a key register $K$ held by the key holder; (ii) the
encoding $U(\bth)=\bigotimes_jU_j(\theta_j)$; (iii) for each selection
$s\in\{1,\dots,m\}$, a $\bth$-independent completely positive trace-preserving
decoder $\mathcal D_s$ applied by the key holder, producing $\rho_s(\bth)$. The
precision accessible along a unit vector $\hat w$ is
$F(\rho;\hat w):=\hat w^\top F_Q[\rho]\,\hat w$, the QFI of $\hat w\cdot\bth$,
where $F_Q$ denotes the symmetric-logarithmic-derivative QFI
matrix~\cite{BraunsteinCaves1994,Paris2009,Liu2020}.

\begin{definition}[Key-selectable private sensing]\label{def:kss}
A protocol is key-selectable with orthonormal menu $\{\hat w_1,\dots,\hat w_m\}$
and precisions $F_1,\dots,F_m>0$ if
\begin{itemize}
\item[(S)] \emph{Selectability:} $F(\rho_s;\hat w_s)\ge F_s$ for every $s$, where $s$
may be chosen after exposure;
\item[(P1)] \emph{Selective privacy:}
$F_Q[\rho_s]=F(\rho_s;\hat w_s)\,\hat w_s\hat w_s^\top$;
\item[(P2)] \emph{Keyless privacy:} for every coalition $C$ of sensors without the
key, $F_Q[\rho_C(\bth)]=0$.
\end{itemize}
We call (P2$'$) the strong form of (P2) in which the joint state of \emph{all}
systems outside the key-holder's register $K'$ (sensors and any eavesdropper)
is $\bth$-independent.
\end{definition}

\paragraph{Threat model.}
The source and the key holder are trusted; the key holder keeps the key $K$ and, in the encrypted-cloning protocol of Sec.~\ref{sec:ghz}, also the probe register $A$, so that there $K'=K\otimes A$.
Sensors are honest but curious and may form coalitions; an eavesdropper may
intercept any distributed system. Privacy then holds even if the eavesdropper
holds the distributed systems; delivering the selected block to the key holder
is a matter of availability, which we do not address. For the key-cost
results we take the global initial state to be pure: if the source is mixed,
its purifying system is counted either among the systems outside $K'$, in which
case (P2$'$) is required for it as well (the conservative choice), or as part of
$K'$, in which case the bounds below apply to the rank of $K'$ together with
the purifier. Selective privacy (P1) refers to the
standard readout in which the sensors release only the selected block: a key
holder who collects all blocks together with the key can in principle access
all block parameters. Oblivious selection against the key holder is not part of
the privacy requirements considered here~\cite{Lo1997};
Proposition~\ref{prop:oblivious} makes that scope precise for the protocol of
Sec.~\ref{sec:ghz}, and
Proposition~\ref{prop:A} below shows why the probe register must belong to
$K'$.

\subsection{The selectability ceiling}

\begin{lemma}[Selectability ceiling]\label{lem:bound}
Every protocol satisfying (S) obeys $\sum_{s=1}^mF_s\le N$.
\end{lemma}

\begin{proof}
Let $\rho_{\rm glob}(\bth)$ be the global state after exposure. Since
$\mathcal D_s$ is $\bth$-independent, monotonicity of the QFI matrix gives
$F_s\le F(\rho_s;\hat w_s)\le\hat w_s^\top F_Q[\rho_{\rm glob}]\hat w_s$.
Completing $\{\hat w_s\}$ to an orthonormal basis and using $F_Q\ge0$,
$\sum_sF_s\le\Tr F_Q[\rho_{\rm glob}]$. Each diagonal element obeys
$[F_Q]_{jj}\le4\Var(Z_j/2)\le1$ (by convexity for mixed states), so
$\Tr F_Q\le N$.
\end{proof}

For $m=2$ this is the duality of Ref.~\cite{Farokhi2026}, there for a fixed
pair of simultaneously estimated directions, whereas here the directions are
alternatives chosen after exposure. That reference also identifies the states
that saturate its two-direction bound -- all equatorial states for $N=2$ and GHZ
states for $N\ge2$ -- so neither the ceiling nor its saturability by GHZ probes
originates here, and we claim neither. What the present paper adds is the step
from a bound on two simultaneously estimated directions to a menu of $m$
alternatives that a key holder resolves after the parameters have acted, the
privacy conditions (P1) and (P2) that are to hold alongside saturation, and
the key resources that post-exposure selection requires, the subject of
Sec.~\ref{sec:keycost}. The bound itself is elementary and serves below only as
a reference point. Its two extremes are a single GHZ probe ($m=1$, $F_1=N$),
private but not selectable, and $N$ independent qubits ($m=N$, $F_s=1$),
selectable but not private; the protocols below occupy neither corner, and
Proposition~\ref{prop:oblivious} locates them precisely.

\subsection{Keyed GHZ blocks}

The simplest protocol meeting all requirements gives every block its own key
qubit. Partition the sensors into $n\ge2$ blocks of sizes $g_b$,
$\sum_bg_b=N$, and write $\hat w_b=g_b^{-1/2}\bm1_b$ for the normalized block
directions and $s_b=\sum_{j\in b}\theta_j=\sqrt{g_b}\,\hat w_b\cdot\bth$ for the
block phases.

\begin{proposition}[Keyed GHZ blocks]\label{prop:keyedghz}
Let each block $b$ share the GHZ state
$(\ket0^{\otimes g_b}\ket0_{N_b}+\ket1^{\otimes g_b}\ket1_{N_b})/\sqrt2$ with a key
qubit $N_b$, let the key holder keep $K=N_1\cdots N_n$, and let the standard
decoder of a released block $k$ keep $S_kN_k$. Then (S) holds with menu
$\{\hat w_b\}_{b=1}^n$ and $F_b=g_b$, together with (P1) and (P2$'$), for every
$n$ and every block partition. Hence $\sum_bF_b=N$, Lemma~\ref{lem:bound} is
saturated, and $\rank\rho_K=2^n$.
\end{proposition}

\begin{proof}
The joint state of all sensors is
$\bigotimes_b\frac12\big(\proj{0^{g_b}}+\proj{1^{g_b}}\big)$, diagonal in the
computational basis and therefore invariant under the imprints; this is (P2$'$).
The state of $S_kN_k$ after exposure is, up to a global phase, the pure state
$(\ket{0^{g_k}}\ket0+e^{is_k}\ket{1^{g_k}}\ket1)/\sqrt2$. It depends on $\bth$
only through $s_k$ and has QFI $1$ for $s_k$, which gives (P1) and
$F(\rho_k;\hat w_k)=g_k$. The key state is $\I/2^n$.
\end{proof}

Proposition~\ref{prop:keyedghz} is the metrological one-time pad: one key qubit
per block. The readout of a selected block uses only its own key qubit, and the other blocks and their key qubits are not involved in it. It meets the full-precision bound of
Theorem~\ref{thm:key2n} with equality, with no condition on the parity of $n$
and no auxiliary register. Under local dephasing of every sensor qubit with
factor $\eta$ the decoded pair keeps coherence $\eta^{g_k}$, so the precision
becomes $g_k\eta^{2g_k}$ at every phase.

\section{GHZ-block encrypted cloning}
\label{sec:ghz}

Keyed GHZ blocks already reach the full-precision end of the trade-off. The
construction that motivated this work, and the one analyzed in this section, in Sec.~\ref{sec:noise} and in
Proposition~\ref{prop:A}, is encrypted quantum
cloning~\cite{YamaguchiKempf2026} of logical qubits stored in the same GHZ
blocks. We note that it attains the same figures of merit and no better
ones, and that its privacy requires a condition on the probe when $n$ is odd
(Theorem~\ref{thm:privacy}), which keyed GHZ blocks do not need. Its relevance is twofold: it connects post-exposure selection to the encrypted-cloning
literature~\cite{Gianini2026c,Gianini2026d,LimLo2026,Khanian2026}, and it shows
that auxiliary registers used by an encoder enter the key accounting
(Proposition~\ref{prop:A}).

\subsection{Protocol}

\begin{figure*}[t]
\centering
\includegraphics[width=\textwidth]{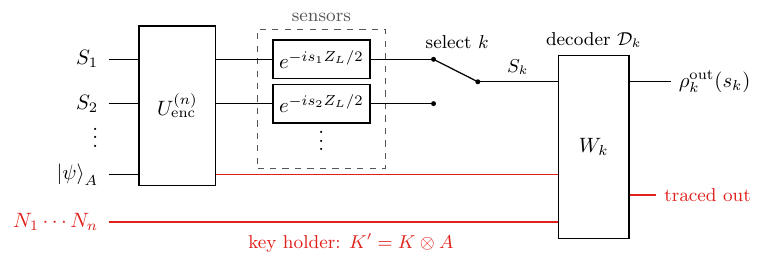}
\caption{Key-selectable private sensing with GHZ-block encrypted cloning. Each
block of $g_b$ sensors stores a logical encrypted clone and acquires the block
phase $s_b=\sum_{j\in b}\theta_j$. After exposure the key holder selects a block
$k$, receives it, and decodes with the key; the output depends on $s_k$ only.
Red lines: registers held by the key holder, $K'=K\otimes A$; the probe register $A$ stays with the key holder
(Proposition~\ref{prop:A}).}
\label{fig:setup}
\end{figure*}

With the block partition of Proposition~\ref{prop:keyedghz}, block
$b$ carries a logical qubit in the repetition code
$\mathcal C_b=\mathrm{span}\{\ket{0}^{\otimes g_b},\ket{1}^{\otimes g_b}\}$,
with $X_L=X^{\otimes g_b}$ and $Z_L=Z_j$ for any $j\in b$. The key holder
prepares logical Bell pairs $\ket{\phi_0}_{S_bN_b}$ between each block and a
key qubit $N_b$ (i.e.\ GHZ$_{g_b+1}$ states) and applies the logical
encrypted-cloning unitary~\cite{YamaguchiKempf2026} to a probe qubit $A$ in
state $\ket\psi$ and the logical signals,
\begin{equation}
U_{\rm enc}^{(n)}=\tfrac12\sum_{\mu=0}^{3}\alpha_\mu^{-1}\,
\sigma_\mu^{(A)}\otimes\bigotimes_{b=1}^{n}\sigma_\mu^{(S_b)},\qquad
\alpha=(1,\,i,\,-i^{\,n+1},\,i),
\label{eq:Uenc}
\end{equation}
with $\sigma_0=\I,\sigma_1=X,\sigma_2=Y,\sigma_3=Z$ acting on the logical
signals. Equivalently, with the Bell basis
$\ket{\phi_\mu}_{SN}=\sigma_\mu^{(S)}\ket{\phi_0}_{SN}$,
\begin{equation}
U_{\rm enc}^{(n)}\ket\psi_A\bigotimes_b\ket{\phi_0}_{S_bN_b}
=\tfrac12\sum_\mu\alpha_\mu^{-1}\,\sigma_\mu\ket\psi_A\bigotimes_b\ket{\phi_\mu}_{S_bN_b}.
\label{eq:enc}
\end{equation}
(The Pauli acts on the signal side of each Bell pair. Placing it on the key
side changes the $\mu=2$ branch by $(-1)^n$, since $Y^\top=-Y$, and yields a
different state for odd $n$; all statements below use the signal-side
convention.) Block $b$ is sent to its sensors; the key holder keeps
$K=N_1\cdots N_n$ and $A$. After exposure, the key holder chooses a block $k$,
the sensors of that block release it, and the key holder applies the logical
decryption unitary~\cite{YamaguchiKempf2026}
\begin{equation}
W_k=\sum_{\mu=0}^{3}\alpha_\mu\,\proj{\phi_\mu}_{S_kN_k}\otimes
\bigotimes_{l\neq k}\sigma_\mu^{\top(N_l)} ,
\label{eq:Wk}
\end{equation}
followed by tracing out the key and the probe register, both of which stay with
the key holder; the standard decoder is
$\mathcal D_k(\rho_{S_kKA})=\Tr_{KA}[W_k\rho_{S_kKA}W_k^\dagger]$, whose output is
the state of the selected logical signal alone.
Figure~\ref{fig:setup} summarizes the protocol.

\begin{lemma}[Logical reduction]\label{lem:logical}
On $\mathcal C_b$, $\bigotimes_{j\in b}e^{-i\theta_jZ_j/2}=e^{-is_bZ_L/2}$ with
$s_b=\sum_{j\in b}\theta_j$, and $\mathcal C_b$ is invariant. The protocol is
therefore exactly the logical encrypted-cloning protocol with local imprints
$e^{-is_bZ_L/2}$.
\end{lemma}

\begin{proof}
Every $Z_j$ with $j\in b$ acts on $\mathcal C_b$ as $Z_L$, and the product of the
phases on $\ket0^{\otimes g_b}$ and $\ket1^{\otimes g_b}$ is
$e^{\mp is_b/2}$.
\end{proof}

For $g_b=1$ the protocol reduces to the single-qubit setting of
Refs.~\cite{YamaguchiKempf2026,Companion}.

Grouping sensor qubits so that each group carries one logical qubit, and so
contributes to the estimated function with a chosen integer weight, is not new:
it is exactly the construction by which Ref.~\cite{Shettell2022b} realizes a
weighted linear function $\sum_ik_i\theta_i$ over a network, starting from a GHZ
state of $\sum_i|k_i|$ qubits grouped into sets of $|k_i|$. What the present
protocol adds to the grouping is the encryption of the logical qubits. The
blocks become individually inaccessible, the function that is read out is no
longer fixed when the probe is prepared, and which block becomes readable is
settled after exposure by the key holder. The cost of that freedom, which has
no counterpart in a protocol with a pre-fixed function, is the subject of
Sec.~\ref{sec:keycost}.

\subsection{Localization and one-out-of-\texorpdfstring{$n$}{n} recovery}

The central technical tool is a pull-through identity that maps a Pauli
operator on the selected signal through encryption and decryption
(Lemma~\ref{lem:pull} in Appendix~\ref{app:pull}). For each Pauli label $b$ it
produces an effective output Pauli $\tau_b^{(n)}$; for the phase generator
$b=Z$ one has
\begin{equation}
\tau_Z^{(n)}=\begin{cases}X,& n\ \text{odd},\\ Y,& n\ \text{even}.\end{cases}
\label{eq:tauZ}
\end{equation}

\begin{theorem}[Localization and one-out-of-$n$ access]\label{thm:local}
For every $n\ge2$, every selected block $k$ and every probe $\rho_A$:
\begin{enumerate}
\item[(a)] the decoded output depends on $\bth$ only through $s_k$,
\begin{equation}
\rho_k^{\rm out}(\bth)=\cos^2\tfrac{s_k}{2}\,\rho_A
+\sin^2\tfrac{s_k}{2}\,\tau_Z^{(n)}\rho_A\tau_Z^{(n)} ;
\label{eq:effchan}
\end{equation}
\item[(b)] its QFI matrix has rank at most one and is supported on the block direction
$\hat w_k=g_k^{-1/2}\bm1_k$ (rank one exactly when $F_Q^{(k)}>0$), with $F(\rho_k^{\rm out};\hat w_k)=g_k\,F_Q^{(k)}$ and,
for a pure probe, $F_Q^{(k)}=1-\langle\tau_Z^{(n)}\rangle_\psi^2$;
\item[(c)] if, after $W_k$ and before the key is traced out, the decryption
unitary $W_j$ of a second block $j\ne k$ is applied to the same key, the
recovered signal $S_j$ is in the state $\I/2$, independently of $\bth$ and of
the probe.
\end{enumerate}
\end{theorem}

Part (a) for $g_b=1$ is the effective dephasing channel of
Ref.~\cite{Companion}; Lemma~\ref{lem:pull} gives a direct proof for every $n$
and arbitrary local unitaries, and Lemma~\ref{lem:logical} lifts it to GHZ
blocks. Part (b) follows because $s_k=\sqrt{g_k}\,\hat w_k\cdot\bth$. At the
rank-changing points $s_k\in\pi\mathbb Z$ of the pure-probe family the QFI is
understood as the continuous limit from regular parameter values, a
convention we also use for the noiseless case $\eta=1$ in Sec.~\ref{sec:noise}. Part (c) is
proved in Appendix~\ref{app:pull} for the sequence $W_jW_k$ acting on the full
key; once $\mathcal D_k$ has traced out the key, no second standard decryption
can be applied at all, so (c) covers the only sequential use of the standard
unitaries. For single-qubit clones the statement of (c) is the single-use
property established in Ref.~\cite{Companion}, proved there for every $n\ge2$
and every sensing axis; it is not claimed here as a new result. What
Appendix~\ref{app:pull} adds is the logical-level version, proved for GHZ blocks
of any sizes and for the phase imprints used here, which is what
Theorem~\ref{thm:sat} and Sec.~\ref{sec:keycost} use; the extension to
arbitrary local unitaries on the signals is checked numerically only and is not
relied upon. It is a property
of standard sequential
recovery (undoing the first decryption restores access to another block, in
agreement with Ref.~\cite{YamaguchiKempf2026}), and it is complemented by the
decoder-independent statement of Proposition~\ref{prop:A}.

\begin{corollary}[Local secrecy and absence of cross-block enhancement]
A party holding one block alone has a maximally mixed logical signal and
zero QFI. If a common physical phase $\phi$ is imprinted on every sensor, the
standard single-block readout gives $F_\phi=g_k^2F_Q^{(k)}$, independently of
$n$, since $s_k=g_k\phi$; along the normalized block direction the
corresponding directional QFI is $g_kF_Q^{(k)}$. Either way the value is set by
the selected block alone: the protocol offers, in the absence of noise, a
within-block enhancement but no enhancement across blocks. Because the recovered QFI matrix has rank at most one, no joint estimation of
incompatible parameters is attempted, so the multiparameter incompatibility
problem~\cite{Holevo1982,Ragy2016,Albarelli2020,MICKepler} is avoided rather than
resolved.
\end{corollary}

\subsection{Saturation and keyless privacy}

\begin{theorem}[Saturation]\label{thm:sat}
With any pure probe $\ket\psi$ obeying $\langle\tau_Z^{(n)}\rangle_\psi=0$, in particular
$\ket\psi=\ket0$, the GHZ-block encrypted-cloning protocol satisfies the selectability condition
(S) with menu $\{\hat w_b\}_{b=1}^n$ and $F_b=g_b$, together with selective
privacy (P1), so $\sum_bF_b=N$ and Lemma~\ref{lem:bound} is saturated for every block partition, at regular parameter values. Keyless privacy (P2), and hence key-selectability in the sense
of Definition~\ref{def:kss}, requires in addition the condition of
Theorem~\ref{thm:privacy}.
\end{theorem}

\begin{proof}
By Theorem~\ref{thm:local}(a,b), $F(\rho_k^{\rm out};\hat w_k)=g_k$ when
$\langle\tau_Z^{(n)}\rangle_\psi=0$, and $\rho_k^{\rm out}$ depends on $\bth$ only
through $s_k$, which gives (P1). For $\ket0$, $\langle X\rangle=\langle Y\rangle=0$,
so the condition holds for both parities.
\end{proof}

Saturation is meant at regular parameter values; at the rank-changing points
$s_k\in\pi\mathbb Z$ it refers to the continuous extension of the QFI adopted
after Theorem~\ref{thm:local}.

\begin{lemma}[Signal-register state]\label{lem:rhoS}
With $A$ and $K$ traced out, the joint state of the logical signals is
\begin{equation}
\rho_S=2^{-n}\Big[\I+\delta_{n\,\mathrm{odd}}\,(-1)^{\frac{n-1}{2}}\,r_Y\,Y_L^{\otimes n}\Big],
\qquad r_Y=\bra\psi Y\ket\psi .
\label{eq:rhoS}
\end{equation}
\end{lemma}

\begin{theorem}[Keyless privacy and parity rule]\label{thm:privacy}
Let $C$ be any coalition of sensors without the key. (i) If $n$ is even,
$F_Q[\rho_C]=0$. (ii) If $n$ is odd and $C$ misses at least one sensor,
$F_Q[\rho_C]=0$. (iii) If $n$ is odd and $C$ contains all sensors,
$F_Q[\rho_C]=r_Y^2B^\top B$ with $B_{bj}=1$ for $j\in b$ and $0$ otherwise, i.e.\
the full coalition accesses the block phases with QFI $r_Y^2g_b$.
\end{theorem}

The two requirements on the probe are not the same one, and they split by
parity. For odd $n$, privacy against the full sensor coalition requires
$r_Y=0$, whereas optimal selectable precision requires $r_X=0$. For even $n$,
keyless privacy holds for every probe, while optimal selectable precision
requires $r_Y=0$. The probe $\ket+$, for instance, is private for every $n$ and
yet gives zero precision when $n$ is odd. The probe $\ket0$ has $r_X=r_Y=0$ and therefore
meets both conditions for either parity; it is the probe used throughout.

The proofs of Lemma~\ref{lem:rhoS} and Theorem~\ref{thm:privacy} are given in
Appendix~\ref{app:privacy}.

Selective privacy (P1) is a property of the standard readout, in which the
sensors release the selected block alone. It is worth recording exactly what
happens when they do not, since this delimits the primitive.

\begin{proposition}[Selection is not oblivious to the key holder]
\label{prop:oblivious}
Take any pure probe with $r_Y=\bra\psi Y\ket\psi=0$ and suppose the key holder
holds $K$, $A$ and \emph{all} signal blocks after exposure. Then the QFI matrix
of the state available to the key holder is, in the block basis
$\{\hat w_b\}_{b=1}^n$,
\begin{equation}
F_Q[\rho_{SKA}(\bth)]=\mathrm{diag}(g_1,\dots,g_n),
\label{eq:oblivious}
\end{equation}
of rank $n$ and trace $N$. Such a key holder is therefore not confined to the
selected direction: the parameters of the unselected blocks remain accessible,
although a decoder that discards those blocks still returns an output obeying
(P1).
\end{proposition}

\begin{proof}
The state $\ket{\Phi_{\rm enc}}$ is pure, so
$F(\hat w_b)=4\Var_{\Phi_{\rm enc}}(\hat w_b\cdot\mathbf Z/2)$. By
Lemma~\ref{lem:rhoS} with $r_Y=0$ we have $\rho_S=\I/2^n$, so each block is
maximally mixed on its code space $\mathcal C_b$ and $\langle Z_L\rangle=0$,
$\langle Z_L^2\rangle=1$ there; with $\hat w_b=g_b^{-1/2}\bm1_b$ and
$s_b=\sqrt{g_b}\,\hat w_b\cdot\bth$ this gives $F(\hat w_b)=g_b$. For the
off-diagonal entries, $\rho_S=\I/2^n=\bigotimes_k\I_k/2$ factorizes, so
$\langle Z_{L,k}Z_{L,l}\rangle=\langle Z_{L,k}\rangle\langle Z_{L,l}\rangle=0$
for $k\neq l$ and they vanish. The matrix has rank $n$, so the state held carries information
about every block, not about block $k$ alone.
\end{proof}

Equation~\eqref{eq:oblivious} says that a key holder in possession of
everything occupies the independent-qubit corner of Lemma~\ref{lem:bound}:
selectable, with the ceiling saturated, and not private. Obliviousness of the
selection against the key holder would be a two-party secure computation, a
setting in which general no-go results are known~\cite{Lo1997}; we do not show
that those results transfer verbatim to the present access model, and we do not
claim obliviousness against the key holder as part of the primitive. The
comparison in Table~\ref{tab:families} is to be read accordingly: the key provides privacy against the sensors and against an eavesdropper, which
is what (P2) and (P2$'$) quantify, together with the ability to fix the readout
direction after exposure. The key holder is trusted, as in any key-based
construction, and it is the release model that places the protocol in the
private corner. Table~\ref{tab:families} compares it with the standard protocol
families.

\begin{table}[t]
\caption{Comparison of representative protocol families for $N$ sensor qubits,
in terms of the number of selectable directions, the directional precision of
each, and keyless privacy. The precision entries for the encrypted-cloning rows
assume a probe satisfying the optimality condition of Theorem~\ref{thm:sat}.}
\label{tab:families}
\begin{ruledtabular}
\begin{tabular}{lcccc}
Protocol & menu $m$ & $F_s$ & $\sum_sF_s$ & keyless privacy (P2)\\
\hline
single GHZ (private parameter estimation) & $1$ & $N$ & $N$ & no under (P2); private for the fixed target\\
independent GHZ blocks, no encryption & $n$ & $g_b$ & $N$ & no\\
encrypted cloning, $g_b=1$ & $N$ & $1$ & $N$ & yes ($r_Y=0$ or $N$ even)\\
keyed GHZ blocks (Proposition~\ref{prop:keyedghz}) & $n$ & $g_b$ & $N$ & yes\\
GHZ-block encrypted cloning (Sec.~\ref{sec:ghz}) & $n$ & $g_b$ & $N$ & yes ($r_Y=0$ or $n$ even)\\
\end{tabular}
\end{ruledtabular}
\end{table}

\section{Noise}
\label{sec:noise}

\begin{proposition}[Local dephasing]\label{prop:noise}
Let every sensor qubit undergo dephasing $\rho\mapsto\frac{1+\eta}{2}\rho
+\frac{1-\eta}{2}Z\rho Z$ before decoding, and let the probe be pure, $\rho_A=\proj\psi$, with
$\langle\tau_Z^{(n)}\rangle_\psi=0$, i.e.\ a unit Bloch vector orthogonal to $\tau_Z^{(n)}$. The
precision along $\hat w_k$ is
\begin{equation}
F(\rho_k^{\rm out};\hat w_k)=g_k\,
\frac{\eta^{2g_k}\sin^2s_k}{1-\eta^{2g_k}\cos^2s_k},
\label{eq:noise}
\end{equation}
which for $0<\eta<1$ is maximal at $s_k=\pi/2$, where it equals $g_k\eta^{2g_k}$.
As a function of a continuous block size this is maximal at
$g^\ast=-1/(2\ln\eta)$. Since $g\eta^{2g}$ is unimodal and blocks contain at least one
sensor, the optimal block size is $g_{\rm opt}=1$ if $g^\ast<1$ (i.e.\
$\eta<e^{-1/2}\approx0.61$), and otherwise whichever of $\lfloor g^\ast\rfloor$ and $\lceil g^\ast\rceil$ gives the larger $g\eta^{2g}$, provided the partition of the $N$ sensors into $n$ blocks allows it (for equal blocks, $g\le N/n$).
\end{proposition}

\begin{proof}
On $\mathcal C_k$ every $Z_j$ acts as $Z_L$, so the $g_k$ dephasing channels
compose to a logical dephasing with factor $\eta_L=\eta^{g_k}$; the channel
commutes with the imprint. Corollary~\ref{cor:B2} (Appendix~\ref{app:pull})
is linear in each Kraus operator and its flag states are orthogonal, so a
logical Pauli channel with weights $(1-q,q)$ on $(\I,Z_L)$ followed by the
imprint is mapped to $\rho_A\mapsto(1-q')\rho_A+q'\tau\rho_A\tau$ with
$1-2q'=\eta_L\cos s_k$. For the stated probe the output Bloch vector has length
$\eta_L\cos s_k$ along a fixed axis, whose QFI is
$\eta_L^2\sin^2s_k/(1-\eta_L^2\cos^2s_k)$; multiplying by $g_k$ converts to the
direction $\hat w_k$.
\end{proof}

\begin{figure}[t]
\centering
\includegraphics[width=\figw]{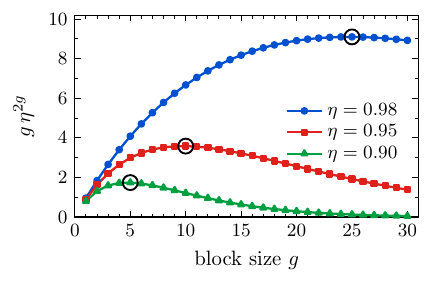}
\caption{Selectable precision at the optimal working point $s_k=\pi/2$ under local
dephasing, $g\,\eta^{2g}$ (Proposition~\ref{prop:noise}), as a function of the block
size $g$. Open circles mark the optimal integer block sizes $g_{\rm opt}=25,10,5$ for
$\eta=0.98,0.95,0.90$, close to the continuous optimum $g^\ast=-1/(2\ln\eta)$.}
\label{fig:noise}
\end{figure}

The limiting cases are as follows. For $\eta=0$ the precision vanishes at all
phases. For $0<\eta<1$ it vanishes at $s_k\in\pi\mathbb Z$, where the numerator of
Eq.~\eqref{eq:noise} is zero and the denominator $1-\eta^{2g_k}$ is not, so no
limit convention is needed. For $\eta=1$ it equals $g_k$ at every regular phase,
with the continuous-limit convention at $s_k\in\pi\mathbb Z$, so no working point
is preferred. Equation~\eqref{eq:noise} has the same form as the depolarizing result for a
decoded single-qubit arm, with visibility $\nu=\eta^{g_k}$. Noise therefore sets
an optimal block size (Fig.~\ref{fig:noise}) and reproduces, within each selectable block, the
familiar trade-off of GHZ metrology under dephasing. The continuous optimum
$g^\ast=-1/(2\ln\eta)$ coincides with the optimal sub-ensemble size obtained for
GHZ-state partitioning under independent dephasing in Ref.~\cite{Zang2025}
[Eq.~(39) there, in the limit of ideal state preparation, with $2q-1=\eta$];
Proposition~\ref{prop:noise} shows that it carries over unchanged to
key-selectable blocks. Keyed GHZ blocks give the
same value $g_k\eta^{2g_k}$ at every phase (Sec.~\ref{sec:model}), so they lead
to the same optimal block size without a preferred working point. The parity dependence of
$\tau_Z^{(n)}$ remains: a probe aligned with $\tau_Z^{(n)}$ gives zero precision,
which is the clone-parity switch of Ref.~\cite{Companion}.

\section{The key cost of post-exposure selection}
\label{sec:keycost}

We now ask how large the key-holder's register must be. Throughout, $K'$
denotes all systems that are neither distributed nor accessible to an
eavesdropper, and $r=\rank\rho_{K'}$.

The bounds below are statements about the access model of Sec.~\ref{sec:model},
and in particular they presuppose the privacy requirement. Variants of
encrypted cloning that replace the key by a threshold of the remaining shares,
as in the secret-sharing readings of the
protocol~\cite{LimLo2026,Gianini2026c,Khanian2026}, fall outside it: a
coalition able to recover without the key is a coalition with nonzero QFI, so
it violates (P2), and Theorem~\ref{thm:key2n} already records that no key at
all is needed once the privacy requirement is dropped. What the theorems below
quantify is therefore the cost of post-exposure selection \emph{together with}
privacy against the sensors, not the cost of selection by itself.

\subsection{Why the probe register belongs to the key}

\begin{proposition}[The probe register must be retained]\label{prop:A}
Let $\tau_n:=\tau_Z^{(n)}$ [Eq.~\eqref{eq:tauZ}].
\begin{enumerate}
\item[(i)] $\rho_{SA}(\bth)$ is $\bth$-independent if and only if $\ket\psi$ is an
eigenstate of $\tau_n$.
\item[(ii)] For such probes the reduced state $\rho_{S_kK}(\bth)$ of the selected
block and the Bell-key register is $\bth$-independent, so every decoder
restricted to $S_kK$ yields zero QFI. The statement does not extend to
$S_kKA$: the information is carried by correlations that involve $A$.
\item[(iii)] Hence, if $A$ is discarded and may be intercepted, keyless privacy
and nonzero precision are mutually exclusive. If instead $A$ is retained, then
$\rank\rho_{KA}=\rank\rho_S=2^n$ whenever $|r_Y|<1$, in particular for the
optimal probe $\ket0$.
\end{enumerate}
\end{proposition}

The proof (Appendix~\ref{app:A}) rests on two exact identities for the encoder:
$U^\dagger Z_{S_j}U=\pm\tau_n\otimes P_j$, with $P_j$ a Pauli string on the
signals, and $U^\dagger(\bar\sigma_{n}\otimes Z^{\otimes n})U=\pm\tau_n$, with
$\bar\sigma_n=Y$ ($X$) for odd (even) $n$. The second identity implies that for a
$\tau_n$-eigenstate the phase imprinted on $S_k$ acts on the global state like
an operator supported on $A$ and on the other blocks, i.e.\ outside $S_kK$. Part (ii) strengthens the zero-QFI statement for these
probes from the standard decoder of Theorem~\ref{thm:local}(a,b) to every
decoder acting on $S_kK$. If $A$ is also available the conclusion changes:
numerically, for $\tau_n$-eigenstates the QFI of $\rho_{S_kKA}$ equals $1$
($n=2,3,4$), so a non-standard decoder that uses $A$ recovers the full
single-block precision. The proposition fixes the threat
model: the encoder's probe register is part of the key.

\subsection{Lower bounds on the key}

\begin{theorem}[Key cost of selectability]\label{thm:keym}
If a protocol satisfies (S), (P1) and (P2$'$) with menu size $m$, then $r\ge m+1$. The key-holder's state therefore needs support dimension at
least $m+1$, i.e.\ at least $\lceil\log_2(m+1)\rceil$ qubits of storage.
\end{theorem}

\begin{theorem}[Key cost of full precision]\label{thm:key2n}
Let the key holder receive only the selected block, with menu
$\hat w_k=g_k^{-1/2}\bm1_k$, $k=1,\dots,n$. If (S) holds with $\sum_kF_k=N$, then
(a) the global state is supported on block-uniform sensor patterns, each with
weight $2^{-n}$, and (b) under (P2$'$), $r\ge2^n$. Under (P2) alone and the global-purity convention of Sec.~\ref{sec:model}, all non-sensor systems together need rank at least $2^n$. Without any privacy requirement no key is needed: a GHZ state within each block attains $F_k=g_k$ and saturates Lemma~\ref{lem:bound}.
\end{theorem}

The proofs are in Appendix~\ref{app:key}. Theorem~\ref{thm:keym} uses a
\emph{mirror lemma}: (P2$'$) implies that every sensor generator commutes with
the state of the systems outside $K'$, so its action on the global state can be
transferred to a commuting Hermitian operator on $K'$. The global QFI matrix is
then a classical covariance over the $r$ support states of $K'$, whose rank is
at most $r-1$, while (S) and (P1) force rank at least $m$.
Theorem~\ref{thm:key2n} follows from convexity of the QFI: saturation requires
every component of the key-holder's state to be a balanced GHZ superposition
within the selected block, and single-block flips connect all $2^n$ patterns.

Keyed GHZ blocks meet Theorem~\ref{thm:key2n} with equality using $n$ key
qubits (Proposition~\ref{prop:keyedghz}). By Proposition~\ref{prop:A}(iii), the
encrypted-cloning protocol with $A$ retained also has
$\rank\rho_{KA}=2^n$ and therefore meets Theorem~\ref{thm:key2n} with equality.
The bound concerns the support dimension of the key-holder's state, not the
number of physical qubits used: $KA$ comprises $n+1$ qubits, but a unitary $V$ on
$KA$ maps the $2^n$-dimensional support onto $n$ qubits times a fixed ancilla
state $\ket0$. The ancilla can be discarded after encoding and re-prepared
before decoding, with the decryption unitaries replaced by
$W_k(\I\otimes V^\dagger)$, so $n$ qubits of stored key suffice. Theorems~\ref{thm:keym} and \ref{thm:key2n} are metrological analogues of
key-size bounds for private quantum channels, where $2n$ bits of key are
necessary and sufficient for $n$ qubits~\cite{AMTW2000} and the bound can be
obtained from a rank argument~\cite{NayakSen2006}, and of share-size bounds in
quantum secret sharing~\cite{Gottesman2000,Imai2005}. They do not follow from
those bounds: the protected object is Fisher information about a parameter
that is generated after distribution, not a quantum message held by a dealer.

\subsection{The complete trade-off for two blocks}

Between selectability alone ($r\ge n+1$) and full precision ($r\ge2^n$) lies a
genuine trade-off. For two single-qubit blocks it can be resolved exactly.

\begin{theorem}[Key--precision trade-off for $n=2$]\label{thm:n2}
Let $n=2$, $g=(1,1)$, under the access model of Theorem~\ref{thm:key2n} and
(P2$'$). Then
\begin{equation}
\max_{r\le3}(F_1+F_2)=24-16\sqrt2\approx1.373,
\end{equation}
attained by
$\ket\Psi=\sqrt a\,\ket{00}_S\ket0_K+\sqrt b\,\ket{10}_S\ket1_K+\sqrt b\,\ket{01}_S\ket2_K$
with $a=\sqrt2-1$, $b=(2-\sqrt2)/2$. With $r=2$ no protocol satisfies (S) for both directions
(Theorem~\ref{thm:keym}); a single selectable direction then has $F\le1$. With
$r=4$, $F_1+F_2=2=N$.
\end{theorem}

\begin{figure}[t]
\centering
\includegraphics[width=\figw]{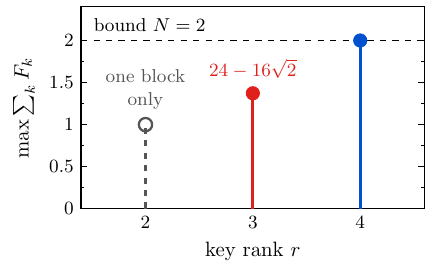}
\caption{Complete key--precision trade-off for two single-qubit blocks
(Theorem~\ref{thm:n2}). Rank $2$ makes only one block
selectable, so the two-direction menu is impossible (Theorem~\ref{thm:keym}) and the open gray marker shows the single-direction value $F\le1$; rank $3$ allows both, with total precision
$24-16\sqrt2$; rank $4=2^n$ is necessary and sufficient for the full value $N$
(Theorem~\ref{thm:key2n}, attained by keyed GHZ blocks,
Proposition~\ref{prop:keyedghz}).}
\label{fig:tradeoff}
\end{figure}

The optimal state satisfies (P1) with an explicit decoder. Tracing the
unselected sensor leaves $\rho_{S_1K}=\proj\chi\oplus b\proj{0,2}$ with
$\ket\chi=\sqrt a\,e^{-i\theta_1/2}\ket{0,0}+\sqrt b\,e^{i\theta_1/2}\ket{1,1}$ (unnormalized); the decoder
$\ket{0,0}\mapsto\ket0\ket{\rm ok}$, $\ket{1,1}\mapsto\ket1\ket{\rm ok}$,
$\ket{0,2}\mapsto\ket0\ket{\rm fail}$ is an isometry on the support of $\rho_{S_1K}$,
completed to a CPTP map arbitrarily on its orthogonal complement. It keeps the
success flag and attains $F_1=4ab/(a+b)$; discarding the flag would lower it to
$4ab$. The value is also reached by an explicit measurement: read the flag and, on
success, measure the qubit in the equatorial basis
$(\ket0\pm e^{i\varphi}\ket1)/\sqrt2$ with $\theta_1-\varphi=\pi/2$ (adaptively
chosen); its classical Fisher information equals $4ab/(a+b)$ at that point. The proof of
optimality (Appendix~\ref{app:n2}) reduces the problem, via (P2$'$) and the
superadditivity of the concave, one-homogeneous function $h(u,v)=4uv/(u+v)$, to
a weighted path on the vertices of the square $\{0,1\}^2$. The resulting curve
is shown in Fig.~\ref{fig:tradeoff}. For general $n$ the analogous star-shaped
state with key rank $n+1$ gives
\begin{equation}
\textstyle\sum_kF_k=\dfrac{4N}{(1+\sqrt n)^2}\qquad(r=n+1,\ \text{equal blocks}),
\label{eq:star}
\end{equation}
attained at central weight $p_0=1/(1+\sqrt n)$. The flagged decoder of
Theorem~\ref{thm:n2} applies verbatim to this state, with $b=(1-a)/n$, so the
value is attained and not merely bounded.

\begin{proposition}[Reduction to weighted trees]\label{prop:tree}
For single-qubit blocks, under the selected-block release model, (S) for all
$n$ blocks, (P2$'$) and $r\le n+1$, the
support of $\rho_S$ consists of the vertices of a tree $T$ on $n+1$ vertices of
$\{0,1\}^n$ whose $n$ edges point in distinct directions, and
$\sum_kF_k\le\sum_{\{x,y\}\in T}h(w_x,w_y)$ with $h(u,v)=4uv/(u+v)$.
\end{proposition}

\begin{proof}
Let $V$ be the support and $H$ the subgraph of $\{0,1\}^n$ induced by $V$. By
(P2$'$), $|V|\le r\le n+1$. By the superadditivity argument of
Appendix~\ref{app:n2}, $F_k\le\sum h(w_x,w_y)$ over the edges of $H$ in direction
$k$, so (S) requires at least one such edge for every $k$. Choose a spanning
forest $F\subseteq H$ with $c$ components; $|F|=|V|-c$. Each edge of $H\setminus F$
closes a cycle with edges of $F$ only, and in the hypercube every cycle uses each
direction an even number of times, so its direction already occurs in $F$.
Hence the number of distinct directions in $H$ is at most $|F|=|V|-c\le n+1-c$.
Requiring $n$ directions forces $c=1$ and $|V|=n+1$: $F$ is a spanning tree
whose $n$ edges have distinct directions. For such a tree the Hamming
distance between two vertices equals their tree distance, so pairs not joined
by a tree edge are at distance at least two and $H=F$. The bound follows from the
superadditivity argument of Appendix~\ref{app:n2}, applied to each direction.
\end{proof}

The star is optimal among the admissible trees, for every $n$.

\begin{theorem}[Optimal protocol at key rank $n+1$]\label{thm:star}
For single-qubit blocks ($N=n\ge2$), under the selected-block release model of
Theorem~\ref{thm:key2n}, every protocol satisfying (S) for all $n$ blocks and
(P2$'$) with $r\le n+1$ obeys
\begin{equation}
\sum_kF_k\le\frac{4n}{(1+\sqrt n)^2}.
\label{eq:starbound}
\end{equation}
Equality requires a star-shaped support with the optimal central and leaf
weights of Eq.~\eqref{eq:star}, up to hypercube symmetries. Together
with Theorems~\ref{thm:keym} and~\ref{thm:key2n} this fixes both ends of the
trade-off: at the smallest key rank that permits an $n$-direction menu the total
precision is $4n/(1+\sqrt n)^2$, and the full value $N$ requires rank $2^n$.
\end{theorem}

\begin{figure}[t]
\centering
\includegraphics[width=\figw]{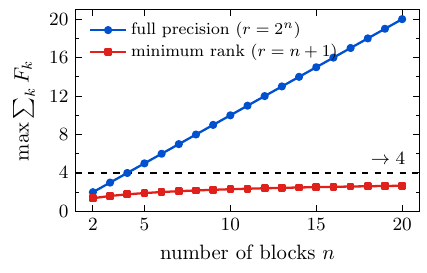}
\caption{The two ends of the key--precision trade-off for single-qubit blocks.
At the minimum rank $r=n+1$ that admits an $n$-direction menu, the largest total
precision is $4n/(1+\sqrt n)^2$ (Theorem~\ref{thm:star}) and stays below $4$ for
every $n$; attaining the full value $N=n$ instead requires rank $2^n$
(Theorem~\ref{thm:key2n}).}
\label{fig:rankgap}
\end{figure}

The two ends of the trade-off scale differently in $n$. At the minimum
admissible key rank the total accessible precision stays bounded,
\begin{equation}
\lim_{n\to\infty}\frac{4n}{(1+\sqrt n)^2}=4 ,
\label{eq:starlimit}
\end{equation}
so a key of rank $n+1$ enables a menu of $n$ directions whose precisions never
sum past $4$, however many blocks the network holds, whereas the full value
$\sum_kF_k=N=n$ of Theorem~\ref{thm:key2n} grows without bound and costs rank
$2^n$ (Fig.~\ref{fig:rankgap}). Between these two ends the trade-off is governed by the entropy of the key
(Sec.~\ref{sec:entropy}).

The proof is given in Appendix~\ref{app:star}. It rests on an identity for the
optimum of a fixed tree: writing $t_{xy}=2w_y/(w_x+w_y)$, stationarity of
$\sum_Th$ reads $\sum_{y\sim x}t_{xy}^{\,2}=\mu$ at every vertex, the optimal
value equals the multiplier $\mu$ because $h$ is one-homogeneous, and summing
the stationarity conditions turns $\mu$ into a sum of edge deviations
$(t_e-1)^2$. Each such deviation is largest on an edge that meets a leaf, and
the star is the only admissible tree all of whose edges do.

The objective $\sum_Th$ is jointly concave in the weights ($h$ is a scaled
harmonic mean). For a fixed tree, averaging an optimal weight vector over the
tree's automorphisms therefore gives an optimum that is invariant under them.
For the star with $n$ leaves this sets all leaf weights equal, $b=(1-a)/n$, and
$\sum_Th=n\,h(a,b)=N\,4a(1-a)/(1+(n-1)a)$ (here $N=n$), maximized at $a=1/(1+\sqrt n)$,
which gives Eq.~\eqref{eq:star}. For $n=3$ the only trees are the star and the
path. For the path with weights $(p_1,p_2,p_3,p_4)$, reversal symmetry gives
$p_1=p_4=x$, $p_2=p_3=y$ with $x+y=\frac12$, and
$2h(x,y)+h(y,y)=16xy+2y=1+6x-16x^2$, maximal at $x=\frac3{16}$ with value
$\frac{25}{16}=1.5625$, below the star value $12/(1+\sqrt3)^2\approx1.608$.
For $n=4$ numerical maximization over the three trees on five vertices
(path $1.675$, fork $1.723$, star $1.778$) again selects the star, as
Theorem~\ref{thm:star} requires.

\subsection{Every key rank: an entropy bound}
\label{sec:entropy}

For single-qubit blocks the whole trade-off reduces to a combinatorial problem
on the hypercube, and its value is controlled by the entropy of the key.
Write $w_x=\bra x\rho_S\ket x$ for the probability of the sensor pattern
$x\in\{0,1\}^n$, $E(V)$ for the hypercube edges with both ends in a vertex set
$V$, and
\begin{equation}
\Phi(w)=\sum_{\{x,y\}\in E(\{0,1\}^n)}h(w_x,w_y),\qquad h(u,v)=\frac{4uv}{u+v},
\label{eq:Phi}
\end{equation}
with $h(0,\cdot)=0$, so that only edges inside the support contribute.

\begin{proposition}[Exact reduction at every key rank]\label{prop:everyrank}
For single-qubit blocks under the selected-block release model, (S) for all $n$
blocks and (P2$'$), the largest total precision at key rank at most $R$ is
\begin{equation}
\sup\sum_kF_k=\sup\big\{\Phi(w):\ |{\rm supp}\,w|\le R,\ E({\rm supp}\,w)
\text{ contains an edge in every direction}\big\}.
\label{eq:everyrank}
\end{equation}
The value is attained by
$\ket\Psi=\sum_{x\in V}\sqrt{w_x}\,\ket x_S\ket x_K$, with the standard decoder
keeping $S_kK$.
\end{proposition}

Proposition~\ref{prop:tree} and Theorems~\ref{thm:n2} and~\ref{thm:star}
evaluate Eq.~\eqref{eq:everyrank} at $R=n+1$; Theorem~\ref{thm:key2n} at
$R=2^n$. The general value obeys a simple bound.

\begin{theorem}[Entropy bound]\label{thm:entropy}
Under the assumptions of Proposition~\ref{prop:everyrank},
\begin{equation}
\sum_kF_k\le\Phi(w)\le H(w)\le S(\rho_{K'})\le\log_2r ,
\label{eq:entropy}
\end{equation}
where $H$ is the Shannon entropy and $S$ the von Neumann entropy, both in bits.
The bound is approached: for every $d\le n$, a total precision arbitrarily close
to $d$ is attainable at key rank $2^d+n-d$, within
$\log_2\big(1+(n-d)2^{-d}\big)\le(n-d)/(2^d\ln2)$ of $\log_2r$.
\end{theorem}

Each unit of total selectable precision therefore costs at least one bit of key
entropy, at every rank and not only at the two ends. Theorem~\ref{thm:key2n}
becomes robust: for single-qubit blocks, a total precision $N-\delta$ requires
$r\ge2^{N-\delta}$, so even approximately full precision needs an exponentially large key rank. Conversely, an unbounded total precision does not by itself require an exponential key rank: a subcube of dimension $d=c\log_2n$ with $n-d$ leaves
attached gives $\sum_kF_k\to c\log_2n$ at a key rank polynomial in $n$. At the
minimum rank the exact value $4n/(1+\sqrt n)^2$ of Theorem~\ref{thm:star} lies
strictly below $\log_2(n+1)$. Table~\ref{tab:everyrank} lists the numerically optimized values of
Eq.~\eqref{eq:everyrank} for $n=3,4$; the entropy bound is met with equality only
at $r=2^n$.

\begin{table}[t]
\caption{Largest total selectable precision $\max\sum_kF_k$ at key rank $r$ for
$n$ single-qubit blocks, from Eq.~\eqref{eq:everyrank} (exhaustive over vertex
sets up to hypercube symmetry), compared with the entropy bound $\log_2r$ of
Theorem~\ref{thm:entropy}. The entry at $r=n+1$ is
$4n/(1+\sqrt n)^2$ (Theorem~\ref{thm:star}).}
\label{tab:everyrank}
\begin{ruledtabular}
\begin{tabular}{lcccccccc}
$n=3$, $r$ & 4 & 5 & 6 & 7 & 8 & & &\\
$\max\sum_kF_k$ & 1.608 & 2.082 & 2.373 & 2.610 & 3 & & &\\
$\log_2r$ & 2 & 2.322 & 2.585 & 2.807 & 3 & & &\\
\hline
$n=4$, $r$ & 5 & 6 & 7 & 8 & 9 & 10 & 11 & 12\\
$\max\sum_kF_k$ & 1.778 & 2.155 & 2.415 & 2.636 & 3.009 & 3.082 & 3.171 & 3.373\\
$\log_2r$ & 2.322 & 2.585 & 2.807 & 3 & 3.170 & 3.322 & 3.459 & 3.585\\
\hline
$n=4$, $r$ & 13 & 14 & 15 & 16 & & & &\\
$\max\sum_kF_k$ & 3.447 & 3.610 & 3.761 & 4 & & & &\\
$\log_2r$ & 3.700 & 3.807 & 3.907 & 4 & & & &\\
\end{tabular}
\end{ruledtabular}
\end{table}

The proofs are in Appendix~\ref{app:entropy}. The second inequality in
Eq.~\eqref{eq:entropy} is a weighted edge-isoperimetric inequality on the
hypercube, proved by induction on $n$ from the superadditivity of $h$ and the
elementary bound $4p(1-p)\le H_2(p)$.

\section{Discussion}

We have identified a sensing primitive in which the readout direction is
chosen privately and after exposure, and we have determined what it costs.
Within the access model and the strong privacy condition (P2$'$) defined in
Sec.~\ref{sec:model}, the price is a key whose rank grows as $2^n$ when the
full precision is required, with a strict trade-off between key rank and
precision below that value: at rank $n+1$ the optimum is $4n/(1+\sqrt n)^2$ and
equality requires an optimally weighted star-shaped support, up to hypercube
symmetries, and for two
single-qubit blocks we resolved the whole curve; at every rank, the total
selectable precision of single-qubit blocks is bounded by the key entropy,
$\sum_kF_k\le S(\rho_{K'})\le\log_2r$ (Theorem~\ref{thm:entropy}). The optimum at
rank $n+1$ stays below $4$
for every $n$ by Eq.~\eqref{eq:starlimit}, so the two endpoints of the trade-off
exhibit distinct scaling: bounded total precision at the minimum admissible
rank, and the full value $N$ only at exponentially larger key support. The probe register of the encoder must be counted as part of that key:
for the encrypted-cloning encoder, discarding it and allowing it to be
intercepted makes keyless privacy and nonzero precision incompatible for any
decoder restricted to the selected block and the remaining key, and not merely
for the standard one. The full-precision bound is attained by keyed
GHZ blocks, one key qubit per block, and also by GHZ-block encrypted cloning,
which does not improve on them but shows that an encoder's probe register counts
as key; the minimum-rank bound is attained by the star-supported state. Both
full-precision constructions combine, in the noiseless setting, Heisenberg
scaling within each block with perfect keyless privacy (for encrypted cloning,
for probes with $r_Y=0$ or for even $n$). Under local dephasing the directional precision of a block is at most $g_k\eta^{2g_k}$, so the block size has a finite
optimum (Proposition~\ref{prop:noise}).

Open questions include explicit saturating
measurements and their classical Fisher information for general key-selectable
protocols and noisy implementations (an adaptive flagged measurement suffices for
the optimum of Theorem~\ref{thm:n2}), noise on the key and on the probe register, partial keys that
unlock subsets of blocks, and continuous-variable realizations, where the
Gaussian no-go results for complete privacy~\cite{deOliveira2026,Alushi2026}
must be reconciled with post-exposure selection.

\section*{Author contributions}

N.K. is the sole author: she conceived the problem, derived the results, carried
out the numerical checks and wrote the manuscript. A large language model
(Claude, Anthropic) was used for language editing, figure styling, literature
searches and independent numerical cross-checks of selected results; all
content was checked and is the responsibility of the author.

\section*{Data availability}

No experimental datasets were used in this study. The numerical results, including Table~\ref{tab:everyrank} and the checks of Appendix~\ref{app:num}, were obtained from the analytical expressions and optimization problems specified in the text and can be reproduced from them.

\appendix

\section{Pull-through identity and sequential recovery}
\label{app:pull}

Pauli operators are labeled by $\mu\in\{0,1,2,3\}\cong\mathbb Z_2\times\mathbb Z_2$,
with $\sigma_\mu\sigma_\nu=\omega_{\mu\nu}\sigma_{\mu\oplus\nu}$ and
$\omega_{\mu\nu}\in\{\pm1,\pm i\}$. We use
$(\I\otimes B)\ket{\phi_0}=(B^\top\otimes\I)\ket{\phi_0}$ throughout and write
$\ket\Phi=\bigotimes_i\ket{\phi_0}_{S_iN_i}$. All statements are at the logical
level (Lemma~\ref{lem:logical}).

\begin{lemma}[Pull-through]\label{lem:pull}
For every $n\ge2$, every block $k$ and every Pauli label $b$,
\begin{equation}
W_k\,\sigma_b^{(S_k)}U_{\rm enc}^{(n)}\ket\psi_A\ket\Phi
=\lambda_b\,\tau_b^{(S_k)}q_b^{(A)}\bigotimes_{l\ne k}\sigma_b^{(S_l)}\,
\mathrm{SWAP}_{AS_k}\ket\psi_A\ket\Phi ,
\label{eq:pull}
\end{equation}
with $\lambda_b=\pm1$ and Pauli labels $\tau_b=\tau_b^{(n)}$, $q_b=q_b^{(n)}$ given in
Table~\ref{tab:pull}. They satisfy $\tau_b\oplus q_b=b$, and $b\mapsto\tau_b$ is a
bijection.
\end{lemma}

\begin{table}[h]
\caption{Pull-through labels of Lemma~\ref{lem:pull}. The signs $\lambda_b$ for
$b=(\I,X,Y,Z)$ are $(1,-1,1,-1)$, $(1,-1,1,1)$, $(1,-1,-1,-1)$, $(1,-1,-1,1)$ for
$n\equiv0,1,2,3\pmod4$.}
\label{tab:pull}
\begin{ruledtabular}
\begin{tabular}{ccccccc}
 & \multicolumn{3}{c}{$n$ even} & \multicolumn{3}{c}{$n$ odd}\\
$b$ & $X$ & $Y$ & $Z$ & $X$ & $Y$ & $Z$\\
\hline
$\tau_b$ & $Z$ & $X$ & $Y$ & $Z$ & $Y$ & $X$\\
$q_b$ & $Y$ & $Z$ & $X$ & $Y$ & $\I$ & $Y$\\
\end{tabular}
\end{ruledtabular}
\end{table}

\begin{proof}
$\sigma_b^{(S_k)}$ maps $\ket{\phi_\mu}_{S_kN_k}\mapsto\omega_{b\mu}\ket{\phi_{b\oplus\mu}}_{S_kN_k}$.
On the component with pair-$k$ label $b\oplus\mu$, $W_k$ contributes
$\alpha_{b\oplus\mu}$ and acts on every other pair as
$\sigma_{b\oplus\mu}^{\top(N_l)}\ket{\phi_\mu}_{S_lN_l}
=\omega_{\mu,b\oplus\mu}\,\sigma_b^{(S_l)}\ket{\phi_0}_{S_lN_l}$. Hence the left-hand
side of Eq.~\eqref{eq:pull} equals
\begin{equation}
\tfrac12\sum_\mu C_b(\mu)\,\sigma_\mu^{(A)}\ket\psi_A\ket{\phi_{b\oplus\mu}}_{S_kN_k}
\bigotimes_{l\neq k}\sigma_b^{(S_l)}\ket{\phi_0}_{S_lN_l},\qquad
C_b(\mu)=\frac{\alpha_{b\oplus\mu}}{\alpha_\mu}\,\omega_{b\mu}\,\omega_{\mu,b\oplus\mu}^{\,n-1}.
\end{equation}
Using $\mathrm{SWAP}_{AS_k}=\frac12\sum_\mu\sigma_\mu^{(A)}\sigma_\mu^{(S_k)}$ and
relabeling $\mu\to q_b\oplus\mu$, the right-hand side has the same form with
$C_b(\mu)$ replaced by $\lambda_b\,\omega_{q_b,q_b\oplus\mu}\,\omega_{\tau_b,q_b\oplus\mu}$,
provided $\tau_b\oplus q_b=b$. The lemma is therefore equivalent to
$C_b(\mu)=\lambda_b\,\omega_{q_b,q_b\oplus\mu}\,\omega_{\tau_b,q_b\oplus\mu}$ for all
$b,\mu$. All factors are fourth roots of unity, and $n$ enters only through
$\omega^{\,n-1}_{\mu,b\oplus\mu}$ and $\alpha_2=-i^{\,n+1}$, i.e.\ only through
$n\bmod4$. This is a finite set of identities, verified in exact arithmetic
for all $b,\mu$ and the four residues of $n$; it yields Table~\ref{tab:pull}.
For $b=0$, Eq.~\eqref{eq:pull} reduces to the recovery identity of
Ref.~\cite{YamaguchiKempf2026}. The permutation $b\mapsto\tau_b$ of
Table~\ref{tab:pull} coincides with the effective Pauli map obtained in
Ref.~\cite{Li2026} for noise on the core signal qubit; what Eq.~\eqref{eq:pull}
adds is the flag label $q_b$ and the sign $\lambda_b$, which are needed for
coherent imprints, for sequential recovery and for the lift to GHZ blocks.
\end{proof}

\begin{corollary}[State after the first decryption]\label{cor:B2}
Write each local imprint as $U_i=\sum_bu_i^b\sigma_b$, and let
$\ket\Omega=\bigotimes_iU_i^{(S_i)}U_{\rm enc}^{(n)}\ket\psi_A\ket\Phi$. Since
$U_l$ ($l\neq k$) acts on $S_l$ only, it commutes with $W_k$, and linearity of
Eq.~\eqref{eq:pull} in $U_k$ gives
\begin{equation}
W_k\ket\Omega=\sum_bu_k^b\lambda_b\,(\tau_b\ket\psi)_{S_k}\otimes\ket{\phi_{q_b}}_{AN_k}
\bigotimes_{l\neq k}U_l^{(S_l)}\ket{\phi_b}_{S_lN_l}.
\label{eq:B2}
\end{equation}
For $n\ge2$ the flag states multiplying $(\tau_b\ket\psi)_{S_k}$ are orthonormal
in $b$, because every spectator pair contributes
$\bra{\phi_{b'}}U_l^\dagger U_l\ket{\phi_b}=\delta_{bb'}$. Therefore
$\rho_k^{\rm out}=\sum_b|u_k^b|^2\tau_b\rho_A\tau_b$ for any input $\rho_A$, independently of all $U_l$ with $l\neq k$.
\end{corollary}

The independence of the unselected imprints is the coherent counterpart of the
invisibility of auxiliary-signal noise shown in Ref.~\cite{Li2026}.

For $U_k=e^{-is_kZ_L/2}$ one has $u_k^0=\cos\frac{s_k}{2}$,
$u_k^Z=-i\sin\frac{s_k}{2}$, which gives Eq.~\eqref{eq:effchan} and proves
Theorem~\ref{thm:local}(a).

\paragraph*{Proof of Theorem~\ref{thm:local}(c).}
Apply $W_j$ ($j\neq k$) to Eq.~\eqref{eq:B2}. Pair $j$ is in
$U_j\ket{\phi_b}=\sum_cu_j^c\omega_{cb}\ket{\phi_{c\oplus b}}_{S_jN_j}$. On the
component with pair-$j$ label $\nu=c\oplus b$, $W_j$ contributes $\alpha_\nu$ and
applies $\sigma_\nu^\top$ to every key qubit except $N_j$. On the pair $AN_k$ this
gives $\sigma_\nu^{\top(N_k)}\ket{\phi_{q_b}}_{AN_k}\propto\ket{\phi_{\tau_b\oplus c}}_{AN_k}$,
using $q_b\oplus b=\tau_b$. On each spectator pair $m\notin\{j,k\}$ it gives
$U_m\sigma_b\sigma_\nu\ket{\phi_0}\propto U_m^{(S_m)}\ket{\phi_c}_{S_mN_m}$. Hence
\begin{equation}
W_jW_k\ket\Omega=\sum_{b,c}\kappa_{bc}\,(\tau_b\ket\psi)_{S_k}\ket{\phi_{\tau_b\oplus c}}_{AN_k}
\ket{\phi_{b\oplus c}}_{S_jN_j}\bigotimes_{m\notin\{j,k\}}U_m^{(S_m)}\ket{\phi_c}_{S_mN_m},
\qquad|\kappa_{bc}|=|u_k^bu_j^c| .
\end{equation}
With $\Tr_{N_j}\ket{\phi_x}\!\bra{\phi_y}=\frac12\sigma_x\sigma_y$ (on $S_j$), the
output of the second decoder is
\begin{equation}
\Gamma_{j|k}=\tfrac12\sum_{b,c,b',c'}\kappa_{bc}\kappa^\ast_{b'c'}
\bra\psi\tau_{b'}\tau_b\ket\psi\,\delta_{\tau_b\oplus c,\tau_{b'}\oplus c'}
\prod_{m\notin\{j,k\}}\delta_{cc'}\,\sigma_{b\oplus c}\sigma_{b'\oplus c'} .
\end{equation}
For $n\ge3$ at least one spectator pair exists, so $c=c'$; the remaining delta
forces $\tau_b=\tau_{b'}$, hence $b=b'$ by bijectivity. Only diagonal terms
survive and $\Gamma_{j|k}=\frac12\sum_{b,c}|u_k^b|^2|u_j^c|^2\I=\I/2$. For $n=2$ there
are no spectators. For phase imprints $b\in\{0,Z\}$ and $c\in\{0,Z\}$; an
off-diagonal term requires $b\neq b'$ and $c\oplus c'=\tau_Z^{(2)}$, which is
impossible since $c\oplus c'\in\{0,Z\}$ and $\tau_Z^{(2)}=Y$. Hence
$\Gamma_{j|k}=\I/2$ for the phase imprints considered in Theorem~\ref{thm:local}. (Beyond
phase imprints, a numerical check with Haar-random single-qubit unitaries on every
signal and random probes gives $\|\Gamma_{j|k}-\I/2\|_1<10^{-14}$ for $n=2,3$;
we do not use this extension.) $\square$

\section{Proofs of Lemma~\ref{lem:rhoS} and Theorem~\ref{thm:privacy}}
\label{app:privacy}

\paragraph*{Lemma~\ref{lem:rhoS}.}
From Eq.~\eqref{eq:enc},
$\rho_S=\frac14\sum_{\mu\nu}\alpha_\mu^{-1}\bar\alpha_\nu^{-1}\bra\psi\sigma_\nu\sigma_\mu\ket\psi
\big(\frac12\sigma_\mu\sigma_\nu\big)^{\otimes n}$, using
$\Tr_N\ket{\phi_\mu}\!\bra{\phi_\nu}=\frac12\sigma_\mu\sigma_\nu$. The diagonal terms
give $2^{-n}\I$. Grouping the off-diagonal terms by $d=\mu\oplus\nu$, the four
contributions cancel pairwise for $d=X$ and $d=Z$ for every $n$, while for $d=Y$
they add up to $4(-1)^{(n-1)/2}$ for odd $n$ and cancel for even $n$. $\square$

\paragraph*{Theorem~\ref{thm:privacy}.}
(i) For even $n$, $\rho_S\propto\I$ on the code space and is invariant under the
exposures. (ii) $Y_L=iX_LZ_L$ contains $X^{\otimes g_b}$; tracing any sensor of
block $b$ removes the correlation term, and the remaining state is diagonal in
the computational basis, hence invariant under $Z$ rotations. (iii) Write
$\rho_C=2^{-n}[\I+cO(\bth)]$ with
$O=\bigotimes_b(\cos s_b\,Y_L+\sin s_b\,X_L)$, $O^2=\I$ and $|c|=|r_Y|$. Then
$\partial O$ anticommutes with $O$; evaluating the symmetric logarithmic
derivative between the two eigenspaces of $O$ gives
$F_Q=c^2\,2^{-n}\Tr[(\partial O)^2]$, and cross terms between different blocks
are traceless, which gives $r_Y^2B^\top B$. $\square$

\section{Proof of Proposition~\ref{prop:A}}
\label{app:A}

Write $\Sigma_\mu=\sigma_\mu^{(A)}\otimes\sigma_\mu^{\otimes n}$ so that
$U\equiv U_{\rm enc}^{(n)}=\frac12\sum_\mu\alpha_\mu^{-1}\Sigma_\mu$, and split
$U=P+Q$ with $P=\frac12(\Sigma_0+\alpha_3^{-1}\Sigma_3)$ and
$Q=\frac12(\alpha_1^{-1}\Sigma_1+\alpha_2^{-1}\Sigma_2)$.

\begin{lemma}[Conjugated generator]\label{lem:conj}
$U^\dagger Z_{S_j}U=X_A\otimes X^{\otimes n}|_{Y\text{ at }j}$ for odd $n$, and
$U^\dagger Z_{S_j}U=-i^{\,n+2}\,Y_A\otimes Y^{\otimes n}|_{X\text{ at }j}$ for even $n$.
\end{lemma}

\begin{proof}
A single-site $Z$ (on $A$ or on any $S_j$) commutes with $\Sigma_0,\Sigma_3$ and
anticommutes with $\Sigma_1,\Sigma_2$, so $Z_{S_j}UZ_{S_j}=Z_AUZ_A=P-Q$ and
$U^\dagger Z_{S_j}U=U^\dagger(P-Q)Z_{S_j}$. Unitarity of $P\pm Q$ gives
$P^\dagger Q+Q^\dagger P=0$ and $P^\dagger P=\frac12\I$ (since $\alpha_3=i$), so
$U^\dagger(P-Q)=2Q^\dagger P$. With $\Sigma_1\Sigma_3=(-i)^{n+1}\Sigma_2$,
$\Sigma_2\Sigma_3=i^{\,n+1}\Sigma_1$ and $\overline{\alpha_\mu^{-1}}=\alpha_\mu$,
\begin{equation}
2Q^\dagger P=\tfrac i2\big(1-(-1)^n\big)\Sigma_1-\tfrac{i^{\,n+1}}2\big(1+(-1)^n\big)\Sigma_2 .
\end{equation}
Multiplying by $Z_{S_j}$ ($XZ=-iY$, $YZ=iX$ at site $j$) gives the stated strings.
\end{proof}

\paragraph*{(i).}
Tracing $N$ from the Bell pairs gives
$\rho_{SA}(\bth)=V_{\bth}U(\psi\otimes\I/2^n)U^\dagger V_{\bth}^\dagger$ with
$V_{\bth}=\bigotimes_je^{-is_jZ_{S_j}/2}$. Since the $Z_{S_j}$ commute, this is
$\bth$-independent iff each $U^\dagger Z_{S_j}U$ commutes with $\psi\otimes\I$, i.e.\ by
Lemma~\ref{lem:conj} iff $[\tau_n,\psi]=0$.

\paragraph*{(ii).}
Let $\bar\sigma_n=Y$ ($X$) for odd (even) $n$ and
$M=\bar\sigma_{n,A}\otimes Z^{\otimes n}$. $M$ commutes with $\Sigma_0,\Sigma_1$ and
anticommutes with $\Sigma_2,\Sigma_3$, so $MU=U_sM$ with
$U_s=\frac12(\Sigma_0+\alpha_1^{-1}\Sigma_1-\alpha_2^{-1}\Sigma_2-\alpha_3^{-1}\Sigma_3)$.
In $U^\dagger U_s$ the diagonal terms cancel, cross terms within $\{0,1\}$ and
within $\{2,3\}$ cancel as in $U^\dagger U=\I$, and cross terms between the two
groups double. With $\beta=i^{\,n+1}$ (so $\alpha_2^{-1}=-\bar\beta$) the
$\Sigma_2$ coefficient $-\bar\beta+(-1)^{n+1}\beta$ vanishes for both parities and
the $\Sigma_3$ coefficient is $-2i$, so $U^\dagger U_s=i\Sigma_3$ and
\begin{equation}
U^\dagger MU=i\Sigma_3M=\varepsilon_n\,\tau_{n,A},\qquad\varepsilon_n=\pm1 .
\end{equation}
If $\tau_n\ket\psi=\lambda\ket\psi$ and $\ket{\Phi_{\rm enc}}=U\ket\psi\ket\Phi$, then
$M\ket{\Phi_{\rm enc}}=\varepsilon_n\lambda\ket{\Phi_{\rm enc}}$, hence
\begin{equation}
Z_{S_k}\ket{\Phi_{\rm enc}}=O_k\ket{\Phi_{\rm enc}},\qquad
O_k=\varepsilon_n\lambda\,\bar\sigma_{n,A}\otimes\textstyle\prod_{j\ne k}Z_{S_j},
\end{equation}
with $O_k$ a Hermitian involution on $A$ and the other blocks. Thus $e^{-is_kZ_{S_k}/2}\ket{\Phi_{\rm enc}}=e^{-is_kO_k/2}\ket{\Phi_{\rm enc}}$, because $O_k$ is a
Hermitian involution with the same action on $\ket{\Phi_{\rm enc}}$ as $Z_{S_k}$. All
imprints commute, so we may apply the one on block $k$ first:
\begin{equation}
V_{\bth}\ket{\Phi_{\rm enc}}
=\Big(\textstyle\bigotimes_{j\neq k}e^{-is_jZ_{S_j}/2}\Big)e^{-is_kZ_{S_k}/2}\ket{\Phi_{\rm enc}}
=R_{\bth}\ket{\Phi_{\rm enc}},\qquad
R_{\bth}:=\Big(\textstyle\bigotimes_{j\neq k}e^{-is_jZ_{S_j}/2}\Big)e^{-is_kO_k/2}.
\end{equation}
$R_{\bth}$ is a unitary acting only on $A$ and $S_{j\neq k}$, and for any unitary $R$
on the traced systems $\Tr_{AS_{\neq k}}[R\xi R^\dagger]=\Tr_{AS_{\neq k}}[\xi]$. Hence
$\rho_{S_kK}(\bth)=\Tr_{AS_{\neq k}}[R_{\bth}\proj{\Phi_{\rm enc}}R_{\bth}^\dagger]=\rho_{S_kK}(\bm0)$.
Because $O_k$ acts on $A$, the argument says nothing about $\rho_{S_kKA}$.

\paragraph*{(iii).}
The global state is pure, so $\rank\rho_{KA}=\rank\rho_S$. By
Lemma~\ref{lem:rhoS}, $\rho_S=2^{-n}(\I+cY_L^{\otimes n})$ with $|c|\le|r_Y|$, whose
eigenvalues $2^{-n}(1\pm c)$ are all nonzero when $|r_Y|<1$; for $\ket0$,
$\rho_S=\I/2^n$. $\square$

\section{Proofs of Theorems~\ref{thm:keym} and \ref{thm:key2n}}
\label{app:key}

Purify the global state as $\ket\Psi\in\mathcal H_{SE}\otimes\mathcal H_{K'}$, where
$E$ collects all systems outside $S$ and $K'$; then
$\ket{\Psi_{\bth}}=(U(\bth)\otimes\I)\ket\Psi$.

\begin{lemma}[Mirror lemma]\label{lem:mirror}
Let $\ket\Psi=\sum_i\sqrt{\lambda_i}\ket{e_i}_{SE}\ket{f_i}_{K'}$ and let $O$ satisfy
$[O,\rho_{SE}]=0$. With $\tilde O:=\sum_{i,i'}\bra{e_{i'}}O\ket{e_i}\ket{f_i}\!\bra{f_{i'}}$
on the support of $\rho_{K'}$: (i) $(O\otimes\I)\ket\Psi=(\I\otimes\tilde O)\ket\Psi$;
(ii) $\tilde O$ is Hermitian if $O$ is; (iii) if $O_1$ and $O_2$ both commute
with $\rho_{SE}$, then $\widetilde{O_1O_2}=\tilde O_2\tilde O_1$ on
that support.
\end{lemma}

\begin{proof}
$[O,\rho_{SE}]=0$ implies $\bra{e_{i'}}O\ket{e_i}=0$ unless $\lambda_{i'}=\lambda_i$,
which gives (i); (ii) is a relabeling; for (iii),
$(O_1O_2\otimes\I)\ket\Psi=(O_1\otimes\I)(\I\otimes\tilde O_2)\ket\Psi
=(\I\otimes\tilde O_2\tilde O_1)\ket\Psi$, and the vectors $(\I\otimes X)\ket\Psi$ determine
$X$ on the support of $\rho_{K'}$.
\end{proof}

\paragraph*{Theorem~\ref{thm:keym}.}
By monotonicity and (P1),
$F_s\hat w_s\hat w_s^\top\le F_Q[\rho_{\rm glob}]=:F_{\rm glob}$; any $v\in\ker F_{\rm glob}$
is orthogonal to every $\hat w_s$, so $\rank F_{\rm glob}\ge m$. Differentiating (P2$'$)
gives $[Z_j,\rho_{SE}]=0$. By Lemma~\ref{lem:mirror}, $G_j:=\tilde Z_j/2$ are
pairwise commuting Hermitian operators on an $r$-dimensional space and
$\ket{\Psi_{\bth}}=(\I\otimes e^{-i\bth\cdot\mathbf G})\ket\Psi$. They are simultaneously
diagonal, $G_j=\sum_ag_j(a)\proj a$, and with $q_a=\bra a\rho_{K'}\ket a$,
\begin{equation}
[F_{\rm glob}]_{jk}=4\sum_{a=1}^rq_a\big(g_j(a)-\bar g_j\big)\big(g_k(a)-\bar g_k\big),
\end{equation}
a centred Gram matrix of $r$ vectors, of rank at most $r-1$. Hence $m\le r-1$.
For non-commuting imprint generators the same argument gives only
$\rank F_{\rm glob}\le r^2-1$. $\square$

\paragraph*{Theorem~\ref{thm:key2n}.}
For every $k$, $F(\rho_k;\hat w_k)\le4\Var(\hat w_k\cdot\mathbf Z/2)\le g_k$, so
$\sum_kF_k=N$ forces $F(\rho_{S_kK'};\hat w_k)=g_k$. Write
$\ket\Psi=\sum_x\ket x_S\ket{\phi_x}_{EK'}$ in the sensor computational basis and
decompose $\rho_{S_kK'}=\sum_{y,e}\proj{\chi_{y,e}}$ with
$\ket{\chi_{y,e}}=(\bra y\bra e\otimes\I)\ket\Psi$, where $y$ runs over
configurations of the other blocks and $e$ over a basis of $E$. Each component
evolves under $G_k:=\hat w_k\cdot\mathbf Z/2$ alone (the other $Z_j$ act on $\bra y$ as
phases). With $p_{y,e}=\|\chi_{y,e}\|^2$ and normalized $\hat\chi_{y,e}$,
\begin{equation}
g_k=F(\rho_{S_kK'};\hat w_k)\le\sum_{y,e}p_{y,e}\,F_Q(\hat\chi_{y,e})
=\sum_{y,e}p_{y,e}\,4\Var_{\hat\chi_{y,e}}(G_k)\le\sum_{y,e}p_{y,e}\,g_k=g_k ,
\end{equation}
by convexity of the QFI, the pure-state formula, and $4\Var(G_k)\le g_k$ (the
spectrum of $G_k$ lies in $[-\sqrt{g_k}/2,\sqrt{g_k}/2]$). Equality throughout forces
$4\Var_{\hat\chi_{y,e}}(G_k)=g_k$ for every component with $p_{y,e}>0$, i.e.\ each such
component is supported on the two extreme eigenspaces $\{0^{g_k},1^{g_k}\}$ of
block $k$ with equal weights. Explicitly, for every configuration $y$ of the
other blocks and every basis vector $e$,
$\|\langle e|\phi_{(y,0^{g_k})}\rangle\|^2=\|\langle e|\phi_{(y,1^{g_k})}\rangle\|^2$ (both sides
vanish when $p_{y,e}=0$), and $\langle e|\phi_{(y,x_k)}\rangle=0$ for non-uniform $x_k$.
Summing over $e$ gives $w(y,0^{g_k})=w(y,1^{g_k})$, i.e.\ $w(x)=w(x\oplus e_k)$ for
every block-uniform pattern $x$, where $e_k$ flips block $k$. Since this holds for every $k$ and single-block flips connect $\{0,1\}^n$, $w(x)=2^{-n}$ on all $2^n$ block-uniform
patterns. Under (P2$'$), $\rho_{SE}=\bigoplus_x\proj x\otimes\sigma_x$ with all
$2^n$ blocks nonzero, so $r=\rank\rho_{SE}\ge2^n$. Under (P2) alone,
$[Z_j,\rho_S]=0$ makes $\rho_S$ diagonal with $2^n$ nonzero entries, and purity
transfers the rank to the complement of $S$. (Diagonality is a consequence of
the privacy assumption: $\ket+^{\otimes n}\ket\phi$ has uniform weights but
$\rank\rho_S=1$, and it violates (P2).) $\square$

\section{Proof of Theorem~\ref{thm:n2}}
\label{app:n2}

\paragraph*{Achievability.}
$\rho_S=\mathrm{diag}(a,b,b,0)$ is $\bth$-independent. Tracing $S_2$,
$\rho_{S_1K}=\proj\chi\oplus b\proj{0,2}$ with
$\ket\chi=\sqrt a\,e^{-i\theta_1/2}\ket{0,0}+\sqrt b\,e^{i\theta_1/2}\ket{1,1}$ up to a global
phase; it depends on $\theta_1$ only, so (P1) holds and
$F_1=4ab/(a+b)$. A decoder that maps $\ket{0,0}\mapsto\ket0\ket{\rm ok}$,
$\ket{1,1}\mapsto\ket1\ket{\rm ok}$, $\ket{0,2}\mapsto\ket0\ket{\rm fail}$ and keeps
the flag preserves this value (discarding the flag lowers it to $4ab$). With
$b=(1-a)/2$, $F_1+F_2=8a(1-a)/(1+a)$, maximized at $a=\sqrt2-1$ with value
$8(\sqrt2-1)^2=24-16\sqrt2$.

\paragraph*{Optimality.}
By (P2$'$), $\rho_{SE}=\bigoplus_x\proj x\otimes\sigma_x$ and
$r=\sum_x\rank\sigma_x$, so at most three patterns $V\subset\{0,1\}^2$ carry
weight $w_x$. Write $\ket\Psi=\sum_{x\in V}\sqrt{w_x}\ket x\ket{\Xi_x}_{EK'}$ and
decompose $\rho_{S_1K'}$ over $s_2$ and a basis of $E$; each component is pure and
rotated by $\theta_1$ on $S_1$, with weights
$u_{s_1}(e)=w_{(s_1,s_2)}\|\langle e|\Xi_{(s_1,s_2)}\rangle\|^2$. Convexity gives
$F_1\le\sum_{s_2,e}h(u_0(e),u_1(e))$ with $h(u,v)=4uv/(u+v)$. Since $h$ is concave and
one-homogeneous it is superadditive, so
$F_1\le\sum_{s_2}h(w_{0s_2},w_{1s_2})$ and likewise
$F_2\le\sum_{s_1}h(w_{s_10},w_{s_11})$. Only edges of the square with both ends in $V$
contribute, and three vertices of the square span one horizontal and one
vertical edge with a common centre. Hence $F_1+F_2\le h(a,b)+h(a,c)$ with centre
weight $a$ and leaf weights $b,c$; concavity of $h(a,\cdot)$ makes $b=c$ optimal,
which returns the symmetric problem above. With $|V|\le2$ at most one edge survives, so (S) cannot hold for both
directions, and the single selectable direction has $F\le h(\frac12,\frac12)=1$. $\square$

\section{Proof of Theorem~\ref{thm:star}}
\label{app:star}

By Proposition~\ref{prop:tree} it is enough to bound
$\Phi(T,w)=\sum_{\{x,y\}\in T}h(w_x,w_y)$, $h(u,v)=4uv/(u+v)$, over trees $T$ on
$n+1$ vertices and weights $w_x\ge0$ with $\sum_xw_x=1$. We drop the
distinct-direction constraint, which only enlarges the feasible set; the star
(centre $x$, leaves $x\oplus e_k$) is admissible, so the resulting bound is
attained within the original problem.

$\Phi$ is continuous on the simplex, so a maximizer exists. From
$\partial_uh(u,v)=4v^2/(u+v)^2$, set
\begin{equation}
t_{xy}:=\frac{2w_y}{w_x+w_y}\in(0,2),\qquad t_{xy}+t_{yx}=2 ,
\label{eq:tdef}
\end{equation}
so that $\partial_{w_x}\Phi=\sum_{y\sim x}t_{xy}^{\,2}$ wherever the weights
involved are positive; we set $h(0,0)=0$, and note that $h$ is not
differentiable at the origin, so the stationarity conditions below are used only
on the positive part of the support.

No maximizer has a vanishing weight. Suppose a maximizer lies on the boundary of
the simplex and put $P=\{x:w_x>0\}$. Since $T$ is connected there is a
zero-weight vertex $z$ adjacent to at least one vertex of $P$. The subgraph
induced by $P$ is a forest, so it contains a vertex $x$ of degree at most one
within it. Stationarity with respect to variations among the positive weights
gives a common multiplier $\mu$, with $\mu=0$ if $x$ is isolated in $P$ and
$\mu=t_{xy}^{\,2}<4$ otherwise, since $t_{xy}<2$ by Eq.~\eqref{eq:tdef}.
Transfer an infinitesimal weight $\epsilon$ from $x$ to $z$. The existing
positive-support contribution falls by $\mu\epsilon+o(\epsilon)$, while the edge
joining $z$ to its neighbour in $P$ is newly activated and contributes
$4\epsilon+o(\epsilon)$, because $\partial_uh(u,v)\to4$ as $u\to0$ at fixed
$v>0$. The directional change in $\Phi$ is therefore at least
$(4-\mu)\epsilon+o(\epsilon)>0$, contradicting optimality. Hence $w_x>0$ for
every $x$ and
\begin{equation}
\sum_{y\sim x}t_{xy}^{\,2}=\mu\qquad\text{for every vertex }x .
\label{eq:stat}
\end{equation}

The interior maximizer is unique, because $\Phi$ is strictly concave there. From
$\nabla^2h(u,v)=-\tfrac{8}{(u+v)^3}\left(\begin{smallmatrix}v^2&-uv\\
-uv&u^2\end{smallmatrix}\right)$ one gets, for any variation $\delta w$,
\begin{equation}
\delta^2\Phi=-8\sum_{\{x,y\}\in T}
\frac{(w_y\delta w_x-w_x\delta w_y)^2}{(w_x+w_y)^3}\le0 ,
\end{equation}
with equality only if $\delta w_x/w_x=\delta w_y/w_y$ on every edge. As $T$ is
connected this forces $\delta w=c\,w$, and $\sum_x\delta w_x=0$ with
$\sum_xw_x=1$ gives $c=0$. Hence $\delta^2\Phi<0$ for every nonzero admissible
variation.
Because $h$ is one-homogeneous, so is $\Phi$, and Euler's identity gives
\begin{equation}
\Phi=\sum_xw_x\,\partial_{w_x}\Phi=\mu :
\label{eq:euler}
\end{equation}
the optimal value of a tree is its multiplier. Summing Eq.~\eqref{eq:stat} over
all $n+1$ vertices and grouping the terms in pairs by edges,
$(n+1)\mu=\sum_e[t_e^{\,2}+(2-t_e)^2]$, where $t_e$ is either orientation of
$e$; with $t^2+(2-t)^2=2(t-1)^2+2$,
\begin{equation}
(n+1)\mu=2n+2\sum_e(t_e-1)^2 .
\label{eq:trace}
\end{equation}
Maximizing $\Phi$ therefore amounts to maximizing the squared edge deviations $(t_e-1)^2$, and Eq.~\eqref{eq:stat} limits how far they can go. If $x$ is a leaf
with neighbour $y$, its condition has a single term, so $t_{xy}=\sqrt\mu$ and
$(t_e-1)^2=(\sqrt\mu-1)^2$ on every edge that meets a leaf; in particular
$\sqrt\mu<2$ by Eq.~\eqref{eq:tdef}. If $\deg x\ge2$, every term of its
condition is strictly positive, so $t_{xy}^{\,2}<\mu$ for each neighbour, i.e.\
$t_{xy}<\sqrt\mu$. An edge whose two endpoints both have degree at least two
therefore satisfies $t_{xy}<\sqrt\mu$ and $t_{yx}<\sqrt\mu$, hence
$2-\sqrt\mu<t_{xy}<\sqrt\mu$ -- which forces $\mu>1$ -- and so
$(t_e-1)^2<(\sqrt\mu-1)^2$. Both endpoints of an edge are leaves only if
$n=1$, so on a tree with $n\ge2$ every edge falls into one of the two cases and
\begin{equation}
\sum_e(t_e-1)^2\le n(\sqrt\mu-1)^2 ,
\label{eq:edgebound}
\end{equation}
with equality exactly when every edge meets a leaf, that is when $T$ has
diameter at most two, that is when $T$ is the star.

Write $q=\sqrt\mu\in(0,2)$ and insert Eq.~\eqref{eq:edgebound} into
Eq.~\eqref{eq:trace}: $q^2(n+1)\le2n+2n(q-1)^2=2n(q^2-2q+2)$, that is
\begin{equation}
(n-1)q^2-4nq+4n\ge0 .
\end{equation}
Its roots are $q_\mp=2\sqrt n/(\sqrt n\pm1)$, and the branch
$q\ge q_+=2\sqrt n/(\sqrt n-1)>2$ is excluded by $q<2$. Hence
$q\le2\sqrt n/(1+\sqrt n)$ and
\begin{equation}
\Phi=\mu=q^2\le\frac{4n}{(1+\sqrt n)^2},
\end{equation}
strictly unless $T$ is the star. On the star with centre weight $a$ and leaf
weights $(1-a)/n$ one has $\Phi=4na(1-a)/(1+(n-1)a)$, whose derivative vanishes
at $(n-1)a^2+2a-1=0$, i.e.\ $a=1/(1+\sqrt n)$, where $1+(n-1)a=\sqrt n$ and
$\Phi=4n/(1+\sqrt n)^2$. The bound is thus attained, only by the star, and
Eq.~\eqref{eq:star} is its value. $\square$

\section{Proofs of Proposition~\ref{prop:everyrank} and Theorem~\ref{thm:entropy}}
\label{app:entropy}

\paragraph*{Proposition~\ref{prop:everyrank}.}
\emph{Upper bound.} By (P2$'$), $\rho_{SE}=\bigoplus_x\proj x\otimes\sigma_x$ with
weights $w_x$, so $r\ge|{\rm supp}\,w|$. Decompose $\rho_{S_kK'}$ over the
configuration $y$ of the other sensors and a basis $e$ of $E$, as in
Appendix~\ref{app:n2}. Each component is pure and rotated by $\theta_k$ on $S_k$,
so convexity of the QFI, the pure-state formula and superadditivity of $h$ give
$F_k\le\sum_yh(w_{(0,y)},w_{(1,y)})$, a sum over the edges in direction $k$;
monotonicity under the decoder transfers the bound to $\rho_k$. (S) requires an
edge in every direction. Summing over $k$ gives $\sum_kF_k\le\Phi(w)$.
\emph{Attainability.} For the stated state $\rho_S={\rm diag}(w)$ is
$\bth$-independent, so (P2$'$) holds, and $\rank\rho_K=|V|$. Tracing the other
sensors leaves $\rho_{S_kK}=\bigoplus_y\proj{\chi_y}$ with
$\ket{\chi_y}=\sqrt{w_{(0,y)}}e^{-i\theta_k/2}\ket0\ket{(0,y)}
+\sqrt{w_{(1,y)}}e^{i\theta_k/2}\ket1\ket{(1,y)}$. The components have orthogonal
key supports and depend on $\bth$ only through $\theta_k$, which gives (P1) and
$F_k=\sum_yh(w_{(0,y)},w_{(1,y)})$. $\square$

\paragraph*{Theorem~\ref{thm:entropy}.}
The first inequality is Proposition~\ref{prop:everyrank}. For the second we show
$\Phi(w)\le H(w)$ for every probability vector $w$ on $\{0,1\}^n$, by induction.
For $n=1$, $\Phi=4w_0w_1\le H_2(w_0)$. For $n>1$ split the cube by the first bit,
$p_a=\sum_zw_{(a,z)}$, and write $w^{(a)}=w_{(a,\cdot)}/p_a$. Edges in the first
direction contribute $\sum_zh(w_{(0,z)},w_{(1,z)})\le h(p_0,p_1)=4p_0p_1\le
H_2(p_0)$ by superadditivity. Edges inside half $a$ contribute
$p_a\Phi(w^{(a)})\le p_aH(w^{(a)})$ by one-homogeneity and the induction
hypothesis. Adding, $\Phi(w)\le H_2(p_0)+\sum_ap_aH(w^{(a)})=H(w)$ by the chain
rule. Next, $\rho_{SE}=\bigoplus_xw_x\hat\sigma_x$ with normalized $\hat\sigma_x$, so
$S(\rho_{SE})=H(w)+\sum_xw_xS(\hat\sigma_x)\ge H(w)$; purity of the global state
gives $S(\rho_{K'})=S(\rho_{SE})$, and $S(\rho_{K'})\le\log_2r$.
For the approach, take the subcube $C_d$ spanned by the first $d$ directions and
the $n-d$ vertices $e_j$, $j>d$, adjacent to its origin, with weight
$(1-\epsilon)2^{-d}$ on each vertex of $C_d$ and $\epsilon/(n-d)$ on each $e_j$ (for $d=n$, the uniform distribution on the full cube gives equality).
Every direction carries an edge, the edges of $C_d$ alone give
$\Phi\ge(1-\epsilon)d$, and $r=2^d+n-d$. $\square$

\section{Numerical verification}
\label{app:num}

These checks complement the analytic proofs and do not replace them. In
particular, the random-state test of Theorem~\ref{thm:keym} is evidence, not a
proof. The checks were carried out with standard numerical libraries and can be
reproduced from the equations given above.

At the system sizes listed below, the analytic statements were checked by
state-vector simulation of
$A,S_1,\dots,S_n,N_1,\dots,N_n$. Lemma~\ref{lem:pull}, including the signs $\lambda_b$ of
Table~\ref{tab:pull}, was verified in exact Gaussian-integer arithmetic for
$n=2,\dots,9$ (two periods of $n\bmod4$, all $b,\mu$) and on the full simulated
state for $n=2,\dots,7$, every $k$ and every $b$ (deviation $<10^{-16}$);
Corollary~\ref{cor:B2} and $\Gamma_{j|k}=\I/2$ hold to $7\times10^{-15}$ in
trace norm with random local unitaries ($n=2,3,4$), and to $3\times10^{-15}$
for $200$ Haar-random imprints per $n=2,3$. Decoded QFI along
$\hat w_k$ equals $g_k$ for $(n,g)=(2,1),(2,2),(2,3),(3,2)$, with zero QFI along other
blocks and intra-block differences. Lemma~\ref{lem:rhoS} was reproduced for
$n=2,\dots,9$, and Theorem~\ref{thm:privacy}(iii) for $(n,g)=(3,1),(3,2),(5,1)$
(error $\le3\times10^{-11}$). Lemma~\ref{lem:conj} and the identity
$U^\dagger MU=\varepsilon_n\tau_{n,A}$ hold exactly for $n=2,\dots,7$; for
$\ket\psi=\ket0$, $\rho_S$ is $\bth$-independent to $10^{-17}$ while $\rho_{SA}$ varies by
$3$--$5\times10^{-2}$ ($n=2,3,4$), and for $\tau_n$-eigenstates the QFI of $\rho_{S_1K}$ vanishes while that of
$\rho_{S_1KA}$ equals $1$. $\rank\rho_{KA}=2^n$ for $n=2,3,4$. The rank bound of
Theorem~\ref{thm:keym} was never violated in $300$ random states satisfying
(P2$'$), and the maximum of $h(a,b)+h(a,c)$ over the simplex agrees with
$24-16\sqrt2$ to $10^{-6}$. The inequality $\Phi(w)\le H(w)$ of Theorem~\ref{thm:entropy} was tested on
$1.5\times10^4$ random and sparse distributions and by direct maximization of
$\Phi-H$ for $n=1,\dots,5$, with no violation (maximum of $\Phi-H$ equal to $0$,
reached on uniform subcubes). For Table~\ref{tab:everyrank}, all vertex sets were enumerated up to hypercube symmetry; for each set the weight problem is concave ($h$ is jointly concave), and its maximum was found by quasi-Newton optimization from four random starting points. The attainability statement of
Proposition~\ref{prop:everyrank} was checked against the QFI of $\rho_{S_kK}$
computed directly. Proposition~\ref{prop:keyedghz} was checked for $n=2,3$ single-qubit blocks:
the QFI matrix of the sensors alone vanishes to $10^{-22}$, the decoded QFI matrix
of block $k$ is $\mathrm{diag}$ with a single entry $1$ at $k$, and
$\rank\rho_K=2^n$. Theorem~\ref{thm:star} was checked by maximizing
$\sum_Th$ over all trees on $n+1$ vertices for $n=2,\dots,5$ (exhaustive, via
Pr\"ufer sequences) and over $4000$ random trees for $n=6,7,8$: the maximum
agrees with $4n/(1+\sqrt n)^2$ to $10^{-7}$ and the best non-star tree is
strictly below it in every case (for example $1.5625$ against $1.6076952$ at
$n=3$ and $1.7228164$ against $16/9$ at $n=4$). Proposition~\ref{prop:noise} was checked by applying
the decryption unitary~\eqref{eq:Wk} to the dephased, imprinted logical state
($n=2$, $\eta_L\in\{1,0.9,0.7\}$, several $s_k$): the decoded QFI agrees with
$\eta_L^2\sin^2s_k/(1-\eta_L^2\cos^2s_k)$ to six digits.

\sloppy

\end{document}